\documentclass[12pt]{article}
\usepackage[margin=1.05in]{geometry}
\usepackage{amsmath,amssymb,amsthm,mathtools}
\usepackage{booktabs}
\usepackage{array}
\usepackage{graphicx}
\usepackage{subcaption}
\usepackage{float}
\usepackage{natbib}
\usepackage{setspace}
\usepackage{algorithm}
\usepackage{algpseudocode}
\usepackage[section]{placeins}
\usepackage{xcolor}
\usepackage[colorlinks=true,linkcolor=blue,citecolor=blue]{hyperref}
\usepackage[bottom]{footmisc}
\usepackage{tikz}
\usetikzlibrary{positioning,arrows.meta,fit,calc}

\newtheorem{definition}{Definition}
\newcommand{\E}{\mathbb{E}}
\newcommand{\Ind}{\mathbf{1}}
\newcommand{\cZ}{\mathcal{Z}}
\newcommand{\Nbar}{\bar{N}}
\newcommand{\cD}{\mathcal{D}}
\newcommand{\cX}{\mathcal{X}}
\newcommand{\cB}{\mathcal{B}}
\newcommand{\cR}{\mathcal{R}}
\newcommand{\BR}{\mathrm{BR}}
\newcommand{\nnp}{\mathbf{\Phi}}
\newcommand{\Vhat}{\hat V}
\newcommand{\What}{\hat W}
\newcommand{\ahat}{\hat\alpha}
\newcommand{\astar}{\alpha^{*}}
\newcommand{\sx}{s^{x}}
\newcommand{\mustar}{\mu^{*}}
\newcommand{\muhat}{\hat\mu}
\newcommand{\VBR}{V^{\BR}}
\newcommand{\Vpol}{V^{\hat\alpha}}

\title{Markov Perfect Industry Dynamics with Deep Learning}
\author{Daniel Yi Xu\footnote{Duke University and NBER. Email: \href{mailto:daniel.xu@duke.edu}{daniel.xu@duke.edu}} \and Yucheng Yang\footnote{University of Zurich and SFI. Email: \href{mailto:yucheng.yang@uzh.ch}{yucheng.yang@uzh.ch}}}
\date{December 2026}

\begin{document}

\renewcommand\thefootnote{}
\footnotetext{We thank Lanier Benkard, Felix Kubler, as well as seminar and conference participants for helpful comments. Yang acknowledges support from the Swiss NSF (\#10003091). The tutorial code for implementing our method is available at \url{https://yangycpku.github.io/DeepIO/}.}
\renewcommand\thefootnote{\arabic{footnote}}
\setcounter{footnote}{0}

\maketitle
\begin{abstract}
Dynamic oligopoly models are central to assessing how competition and government policies shape the evolution of market structure. Their empirical application, however, has been constrained by the computational complexity of solving Markov perfect equilibrium in industries with many heterogeneous firms. We develop a deep learning method that exploits the ability of neural networks to learn equilibrium value and policy functions across industry states while preserving the information structure and strategic environment of the original equilibrium. In the canonical quality ladder model, our method accurately approximates equilibria in industries with hundreds of firms in minutes. We use the scalability of our method to revisit two economic questions. First, how much information about their competitors do firms need to track to make nearly optimal investment decisions? We find that detailed information about the distribution of competitors remains valuable even in industries with 200 firms. Second, we revisit the welfare implications of carbon pricing in the U.S. cement industry. Extending the analysis of \citet{fowliereguantryan2016} to all 20 regional markets preserves their ranking of alternative carbon policies while increasing the estimated aggregate loss in domestic economic surplus by about a half.
\end{abstract}

\newpage
\section{Introduction}

Some of the most consequential industries in the world economy are increasingly populated by large firms competing across national boundaries. Electric vehicles, batteries, and more recently, AI and data centers are prominent examples. Governments around the world are increasingly interested in actively shaping the future landscape of these industries and developing the technological capability of their domestic firms. The effectiveness of these policies depends on how firms respond over time, both to government policies and to the strategic decisions of their competitors at home and abroad. In these industries, there are often too few firms to ignore strategic interactions. Meanwhile, technological rivalry takes place through long-term investments and makes dynamics indispensable.

The natural framework for studying these questions is a dynamic oligopoly model with Markov perfect equilibrium (MPE) \citep{maskintirole1988}. Since the seminal contributions of \citet{ericsonpakes1995} and \citet{pakesmcguire1994}, this framework has become a cornerstone of industrial organization research. Yet, more than three decades later, the difficulty of computing an MPE continues to limit its empirical applications. As the number of firms increases, both the number of possible industry structures and the ways how the industry evolves can grow rapidly with the number of firms. Many industries of considerable economic and policy interest have too few firms for competitive models to be appropriate, but too many for conventional methods of solving dynamic oligopoly models of MPE to be practical.

Over the years, researchers have made considerable progress in circumventing this computational challenge. One influential line of research develops alternative equilibrium concepts that restrict the information firms use in making strategic decisions, including oblivious equilibrium \citep{weintraubbenkardvanroy2008} and moment-based Markov equilibrium \citep{ifrachweintraub2017}. Another line of research develops two-step estimators that recover structural parameters without explicitly solving for the equilibrium \citep{aguirregabiriamira2007, bajaribenkardlevin2007, pakesostrovskyberry2007, pesendorferschmidtdengler2008}. These advances have substantially broadened the scope of empirical work on dynamic oligopoly.

However, even when structural parameters can be estimated without solving the dynamic game, evaluating the equilibrium consequences of alternative government policies still requires solving the model under each policy regime. The computational challenge becomes particularly acute when the objective is to characterize optimal policies. The computational burden grows further when multiple governments strategically choose their policies in response to one another. Consequently, equilibrium computation remains a major bottleneck for quantitative policy analysis in increasingly globalized competitions.

In this paper, we develop a deep learning method for computing Markov perfect equilibria in dynamic oligopoly models with a large number of heterogeneous firms. Our central idea is to approximate the equilibrium value and policy functions with neural networks (NNs), a class of high-dimensional function approximators, while preserving the information structure and strategic environment of the original economic model. Building on the insights of \citet{pakesmcguire2001}, we train the neural networks on a sample of industry states and evaluate expectations by Monte Carlo integration over sampled successor states. By learning the underlying functional relationships between industry states and equilibrium behavior, neural networks allow us to share information across industry states and substantially reduce the computational cost of solving for equilibrium.

We illustrate the performance and economic implications of our method in three applications. We begin with the canonical quality ladder model of \citet{pakesmcguire1994}. In industries where conventional methods remain computationally feasible, our method closely reproduces the benchmark MPE. We then increase market size more than fiftyfold and allow for as many as $320$ firms. Despite the substantial increase in the dimensionality of the problem, we find little deterioration in the accuracy of our equilibrium approximations. Computation takes about six to thirteen minutes on a single GPU across the range of market sizes we consider.

The scalability of our method allows us to revisit an important question in the literature. How much information about their competitors do firms need to track to make nearly optimal strategic decisions? We compare our solutions with the moment-based Markov equilibrium (MME) of \citet{ifrachweintraub2017}, in which firms track dominant competitors individually and summarize the distribution of fringe competitors with a small number of moments. A natural conjecture, advanced by \citet{ifrachweintraub2017}, is that the distinction between MME and MPE becomes less important as the number of firms increases.

In their quality ladder model, we find that economically meaningful differences in equilibrium strategies persist even in industries with 200 firms. The gains from unilateral deviations under MME remain on the order of 0.5--3\% of firm value, compared with approximately $10^{-4}\%$ under our NN approximation of MPE. Although individual fringe firms become increasingly small as the industry grows, the distribution of intermediate-quality competitors continues to convey valuable information for firms' strategic decisions. Our method thus also complements the MME approach by providing a benchmark for assessing its accuracy and guiding the choice of which competitors and industry moments to track.

Our third application revisits the welfare implications of the environmental regulation in the U.S. cement industry by \citet{fowliereguantryan2016}. In the original paper, the authors restrict their counterfactual analysis to regional markets with at most five incumbent firms due to computational constraints. Four large markets that account for nearly one-third of the industry's production capacity were left out. These omitted markets are also among the most competitive and all face import competition, two considerations central to the welfare evaluation of carbon pricing.

Our deep learning method allows us to solve the policy counterfactual for all $20$ regional markets. Reassuringly, we find that the ranking of alternative carbon policies in the paper extends to the omitted markets. Including these markets increases the estimated aggregate loss in domestic economic surplus by 44 - 48\% across the three policies, roughly in proportion to their production capacity. However, once the environmental benefits of carbon were taken into account, the increase in aggregate welfare loss instead ranges from 25\% to 47\% and is sensitive to the policy instruments.

Taken together, these applications illustrate how the advances in our deep learning computational methods can broaden the scope of economic questions amenable to dynamic oligopoly analysis. This allows researchers to study industries with substantially more firms and richer form of firm heterogeneity while retaining the familiar equilibrium framework of \citet{ericsonpakes1995}. This makes the framework particularly suitable to understand how industrial or trade policy in various countries reshapes the incentives of firms around the world.

\paragraph{Related literature.} We contribute to several strands of literature. First, there has been a large body of work on computing Markov perfect equilibria of dynamic oligopoly models, see \cite{doraszelskipakes2007, aguirregabiriacollardwexlerryan2021} for surveys. The conventional method of \citet{pakesmcguire1994} stores and updates firm values and policies at every industry state and computes expectations by summing over all possible successor states. \citet{pakesmcguire2001} update values only at the states that are visited in the simulation, and they evaluate expectations using averages over Monte Carlo simulation. \citet{fariassaureweintraub2012} also sample states by simulation, and they represent the value function by a linear combination of basis functions. \citet{doraszelskijudd2012} and \citet{arcidiaconoetal2016} formulate dynamic games in continuous time, where firms' states change one at a time and expectations over transitions are cheaper to compute. Despite impressive progress, computing MPE remains difficult for industries with dozens or hundreds of firms. We bring recent advances in deep learning based computational methods to this literature and show that scaling up to industries of this size is now feasible. We use neural networks to represent the high-dimensional value and policy functions and use Monte Carlo simulation to sample states and evaluate expectations. Because of the representation capability of neural networks and the computational efficiency of deep learning algorithms, our method scales well to large industries.

Second, a growing literature, mostly in macroeconomics and finance, solves dynamic economic models with deep learning \citep[see][for a survey]{fernandezvillaverde2026}. These models typically feature competitive markets without strategic interaction \citep[e.g.,][]{maliarmaliarwinant2021, azinovicgaegaufscheidegger2022, duarteduartesilva2024, hanyange2026}. There are a few exceptions. In \citet{jungerman2026}, one dominant employer internalizes how its wages affect the labor market, and in \citet{covarrubias2021}, the firms in each sector set prices strategically. \citet{kahoumaliar2026} solve for an MPE of a game between an agent's current and future selves. There are several recent applied industrial organization studies that share related ideas. \citet{bodere2026} trains neural networks to predict static profits and approximates the value function of a dynamic game by a linear combination of basis functions from these neural networks. \citet{sandiumengeiboy2026} uses neural networks to solve for the MPE of a dynamic pricing game and studies vertical mergers in markets with three to six downstream firms. We contribute a general method for the workhorse models of industry dynamics in the tradition of \citet{ericsonpakes1995}. In these models, firms invest, enter, and exit, and each firm anticipates how its investment affects the future decisions of all its rivals. We thus go beyond the competitive mean field limit and solve for strategic equilibria among a finite number of firms, including those in large industries.

\section{Canonical Model of Markov Industry Dynamics}\label{sec:canonical}
Our method applies to a broad class of dynamic oligopoly games, and we illustrate it with the general framework pioneered by \citet{ericsonpakes1995}, which is flexible enough to accommodate both continuous and discrete choices in a dynamic oligopoly game. To facilitate comparison with the existing computational examples in \citet{pakesmcguire1994} and \citet{doraszelskipakes2007}, we follow their setup closely here.

\subsection{Model Setup}\label{sec:env}

Consider an industry with an infinite horizon in discrete time and $\Nbar$ firm slots. Firms discount future payoffs by $\beta \in (0,1)$. Each firm $i$ has an individual state $\omega_{it} \in \Omega$, where $\varnothing \in \Omega$ denotes an empty slot associated with a potential entrant. An exogenous aggregate state $z_t \in \cZ$ follows a Markov chain.

At the beginning of each period, firms observe all individual states and the aggregate state. Each firm $i$ privately draws a vector of shocks $\varepsilon_{it} = \{\varepsilon_{it}(d)\}_d$ from a common distribution, independently across firms and periods. Firms simultaneously choose discrete actions $d_{it} \in \cD(\omega_{it})$, such as entry or exit, and continuous actions $x_{it} \in \cX(\omega_{it},d_{it})$, such as investment or price. Firm $i$ earns the flow payoff
\begin{equation}\label{eq:genflow}
\pi\big(\omega_{it},d_{it},x_{it};\ z_t, \{(\omega_{jt},d_{jt},x_{jt})\}_{j \ne i}\big) + \varepsilon_{it}(d_{it}),
\end{equation}
where the braces denote the unordered collection of rivals' states and actions. Conditional on current states and actions, individual state transitions are independent across firms, with $\omega_{i,t+1} \sim f(\cdot \mid \omega_{it},d_{it},x_{it};\ z_t)$.

\paragraph{Equilibrium.}\label{sec:mpe} We focus on symmetric and anonymous Markov perfect equilibria (MPE) \citep{maskintirole2001,doraszelskipakes2007}. Let $s_{-i}$ denote the unordered collection of firm $i$'s rival states, so that $(z,\omega_i,s_{-i})$ represents its observable state vector. A symmetric and anonymous Markov strategy $\alpha = (P,X)$ specifies a common mapping from this state vector to discrete choice probabilities $P(d \mid z,\omega_i,s_{-i})$, integrated over the firm's private shocks, and continuous actions $X(z,\omega_i,s_{-i},d)$ conditional on the discrete choice.

Given rivals' strategy $\alpha$, a firm's ex ante value function, before the realization of its private shocks, satisfies
\begin{equation}\label{eq:genbellman}
\begin{aligned}
V(z,\omega_i,s_{-i}) = \E_{\varepsilon} \max_{d \in \cD(\omega_i)} \Big\{ & \max_{x \in \cX(\omega_i,d)} \E\Big[ \pi\big(\omega_i,d,x;\ z, \{(\omega_j,d_j,x_j)\}_{j \ne i}\big)\\
&+ \beta V(z',\omega'_i,s'_{-i}) \,\Big|\, z,\omega_i,s_{-i},d,x \Big] + \varepsilon(d) \Big\},
\end{aligned}
\end{equation}
where the inner expectation is taken over rivals' shocks and actions and the transitions of the aggregate and individual states. We denote the right-hand side of Equation~\eqref{eq:genbellman} by $\cB(V;\alpha)$.

\begin{definition}[Markov perfect equilibrium]\label{def:mpe}
A symmetric and anonymous Markov perfect equilibrium (MPE) is a pair $(V,\alpha)$, with $\alpha=(P,X)$, such that $V=\cB(V;\alpha)$ and $\alpha$ is a best response to itself at every state. Specifically, the continuous policy $X$ attains the inner maximum in Equation~\eqref{eq:genbellman}, and $P(d \mid z,\omega_i,s_{-i})$ is the probability, over the firm's private shocks, that $d$ is selected by the outer maximization.
\end{definition}

\paragraph{The quality ladder model.} We illustrate the framework with the quality ladder model of \citet{pakesmcguire1994}. Here entry follows incumbents' choices, and private payoff shocks are absent. Each incumbent firm differs in its quality level $\omega_{i} \in \{1, \dots, K\}$ on a ladder of $K$ levels, measured relative to an outside good. The industry state $s = (s_{1}, \dots, s_{K})$ counts the incumbents on each level $l=1,..,K$, and the number of incumbent firms $n(s) = \sum_{l=1}^K s_l \leq \Nbar$. Firm $i$'s state vector is $(\omega_i,s)$, and $s_{-i}=s-e_{\omega_i}$ denotes its rival counts, where $e_{\omega_i}$ is the unit vector corresponding to quality level $\omega_i$.

\emph{Product Market} The market consists of a measure \(M\) of consumers, each of whom buys one unit of product or the outside good. A consumer obtains the utility $g(\omega_{j}) - p_{j} + \epsilon_j$ from firm $j$ at price $p_{j}$ and $\epsilon_0$ from the outside good. The taste shocks $\epsilon_j$ are type-I extreme value, independent and identically distributed across consumers and options. The function $g$ is increasing, concave, and bounded above. Consumer choices give firm $i$ the logit market share $\sigma_i(p) = e^{g(\omega_{i}) - p_{i}} / \big(1 + \sum_{j=1}^{n} e^{g(\omega_{j}) - p_{j}}\big)$ at the price vector $p = (p_{1}, \dots, p_{n})$ of the $n = n(s)$ incumbents. With constant marginal cost $\mathit{mc}$, the Bertrand--Nash prices are unique \citep{caplinnalebuff1991} and solve
\begin{equation*}\label{eq:foc}
p_{i} - \mathit{mc} = \frac{1}{1 - \sigma_i(p)}, \qquad i = 1, \dots, n,
\end{equation*}
and a firm with quality level $\omega_{i}$ earns the static product-market profit
\begin{equation*}\label{eq:profit}
\pi(\omega_{i}, s_{-i}) = M \sigma_i(p)\, (p_{i} - \mathit{mc}).
\end{equation*}

\emph{Quality Transitions.} A continuing incumbent invests $x_i\geq0$ at unit cost and draws an innovation outcome $\nu_i\in\{0,1\}$, with success probability $\rho(x_i)=ax_i/(1+ax_i)$. $a>0$ measures investment efficiency. Investment outcomes are conditionally independent across firms and periods. Each period, independently of these outcomes and past shocks, a common shock $\zeta\sim\operatorname{Bernoulli}(\delta)$ captures improvements in the outside good. Relative quality therefore evolves according to
\begin{equation}\label{eq:motion}
\omega_i'=\omega_i+\nu_i-\zeta.
\end{equation}
Following \citet{pakesmcguire1994}, we choose the upper bound $K$ sufficiently large that firms at the upper boundary optimally choose zero investment. Firms reaching level zero ($l=0$) leave the industry and receive the scrap value at the beginning of the next period, so we impose the boundary condition $V(0,s')=\phi$.

\emph{Exit, entry and timing.} Let $s$ be the beginning of period industry state. Incumbents decide whether to exit; those that exit receive $\phi$ and do not produce or invest. The surviving incumbents form the post-exit state $\sx$. If $n(\sx)<\Nbar$, one potential entrant may pay the sunk cost $\phi^e$ to initiate entry. Entry is decided before incumbent investment. The entrant does not operate or invest during setup and begins the following period at level $\omega^e-\zeta$. Continuing incumbents earn operating profits from the product market equilibrium, invest, and transition according to equation~\eqref{eq:motion}. The entry and scrap values are known, with $\phi^e>\beta\phi$.

\emph{Policy and Value Functions.} An incumbent firm chooses an investment $x(\omega_i,s)\geq0$ and an exit decision $\chi(\omega_i,s)\in\{0,1\}$. Given rivals' exit policies, each element of the surviving rival state vector $s_{-i}^x$ is given by
\[
s_{-i,l}^x =(1-\chi(l,s))(s_l-\Ind\{l=\omega_i\}), \qquad l=1,\dots,K.
\]
Conditional on the focal firm staying, the post-exit industry state is $\sx=s_{-i}^x+e_{\omega_i}$, at which the potential entrant chooses an entry decision $\lambda(\sx)\in\{0,1\}$. The strategy $\alpha=(x,\chi,\lambda)$ is symmetric and anonymous.

Given rivals and a potential entrant who follow $\alpha$, the incumbent's Bellman equation is
\begin{equation}\label{eq:bellman}
V(\omega_i,s) = \max\Big\{\phi,\ \pi(\omega_i,s_{-i}^x) +\max_{x\geq0}\Big[ -x+\beta\,\E[V(\omega'_i,s')\mid\omega_i,s,x] \Big]\Big\},
\end{equation}
where the firm either exits for the scrap value $\phi$ or stays, earns $\pi(\omega_i, s_{-i}^x)$, invests $x$, and moves to the level $\omega'_i$ according to equation~\eqref{eq:motion}.

Let $W(\nu \mid \omega_i, s) = \E[V(\omega'_i, s') \mid \omega_i, s, \nu]$ be the continuation value given the firm's own outcome $\nu$. Because current investment affects the transition only through $\rho(x)$, taking rivals' policies and the entry policy as given, we can write the expected value as
\[
\E\big[V(\omega'_i, s') \,\big|\, \omega_i, s, x\big] = \big(1 - \rho(x)\big)\, W(0 \mid \omega_i, s) + \rho(x)\, W(1 \mid \omega_i, s) = W(0 \mid \omega_i, s) + \rho(x)\, \Delta W(\omega_i, s),
\]
where $\Delta W = W(1 \mid \cdot) - W(0 \mid \cdot)$ is the value of a success. Each of the $s_{-i,l}^x$ surviving rivals at quality level $l$ succeeds independently with probability $\rho_l = \rho(x(l, s))$, and
\begin{equation}\label{eq:W}
W(\nu \mid \omega_i, s) = \underbrace{\sum_{\zeta \in \{0, 1\}} \delta^{\zeta} (1 - \delta)^{1 - \zeta} \sum_{u} \Big[ \prod_{l=1}^{K} \binom{s_{-i,l}^x}{u_l} \rho_l^{u_l} (1 - \rho_l)^{s_{-i,l}^x- u_l} \Big]}_{\text{sum over $\zeta$ and $2^{n-1}$ joint outcomes of the $n-1$ rivals}}\, V\big(\omega_i + \nu - \zeta,\ s'\big),
\end{equation}
where $u = (u_1, \dots, u_K)$, with $0 \le u_l \le s_{-i,l}^x$, counts the rivals' successes on each level. The successor state $s'$ places every continuing firm on its next level by equation~\eqref{eq:motion}, drops the firms that either exit or reach level 0, and adds an entrant on level $\omega^e - \zeta$ if $\lambda(s^{x}) = 1$.

Optimal investment solves the first-order condition of the inner maximum in equation~\eqref{eq:bellman}, with $x = 0$ if $\Delta W < 0$, and the firm exits when staying is worth no more than the scrap value:
\begin{align}
x(\omega_i, s) &= \max\Big\{0,\ \frac{1}{a}\Big(\sqrt{\beta a\, \Delta W(\omega_i, s)} - 1\Big)\Big\}, \label{eq:x}\\
\chi(\omega_i, s) &= \Ind\Big\{\pi(\omega_i, s_{-i}^x) - x(\omega_i, s) + \beta\big[W(0 \mid \omega_i, s) + \rho\big(x(\omega_i, s)\big)\, \Delta W(\omega_i, s)\big] \le \phi\Big\}. \label{eq:chi}
\end{align}
The potential entrant enters if the value of entry covers its cost and fewer than $\Nbar$ firms remain:
\begin{align}
V^e(\sx) &= \beta\, \E\big[V(\omega^e - \zeta,\ s'^{e}) \mid \sx\big], \label{eq:Ve}\\
\lambda(\sx) &= \Ind\big\{V^e(\sx) \ge \phi^e\big\} \ \text{ if } n(\sx) < \Nbar, \qquad \lambda(\sx) = 0 \ \text{ otherwise}. \label{eq:lambda}
\end{align}
The expectation integrates over the common shock and the surviving incumbents' innovation outcomes, and $s'^e$ denotes the successor industry state conditional on entry.

A symmetric Markov perfect equilibrium in pure strategies consists of a value function $V$ and policies $\alpha=(x,\chi,\lambda)$ satisfying equations~\eqref{eq:bellman}--\eqref{eq:chi} for every incumbent state $(\omega_i,s)$ with $s_{\omega_i}\geq1$, and equations~\eqref{eq:Ve}--\eqref{eq:lambda} for every feasible entry state. The policies are consistent with the transition probabilities used in computing incumbent and entrant continuation values.

\subsection{Conventional Computation Method: \texorpdfstring{\citet{pakesmcguire1994}}{Pakes and McGuire (1994)}}\label{sec:conv}
The conventional method computes an MPE by iterating jointly on values and policies stored at \textit{every} state vector \citep{pakesmcguire1994,doraszelskipakes2007}. It starts from an initial guess of the values $V^0$ and the policies $\alpha^0$. In iteration $j = 1, 2, \dots$, it computes at every state vector the best reply $\alpha^j$ to rivals who follow $\alpha^{j-1}$: the actions that attain the maxima in equation~\eqref{eq:genbellman} when $V^{j-1}$ gives next period's values, with every expectation summed over the rivals' joint outcomes. Then the best reply $\alpha^j$ and its value $V^j = \cB(V^{j-1}; \alpha^{j-1})$ replace the previous entries of the table. The iteration continues until changes in both values and policies fall below a prescribed tolerance. Its values and policies then satisfy the conditions of Definition~\ref{def:mpe} at every state vector up to the tolerance, and we call them the exact MPE $(V^*, \astar)$.

In the quality ladder model of Section~\ref{sec:env}, the optimal investment policy has a closed form, eliminating the need for numerical optimization within each state. Algorithm~\ref{alg:conv} presents the steps of the conventional method to solve this model.

\begin{algorithm}[!ht]
\caption{The conventional method in the quality ladder model}\label{alg:conv}
\begin{algorithmic}[1]
\renewcommand{\algorithmicrequire}{\textbf{Input:}}
\renewcommand{\algorithmicensure}{\textbf{Output:}}
\Require a table of values $V^0$ and policies $\alpha^0$ at every state vector; a tolerance
\Ensure values $V$ and policies $\alpha$ at every state vector
\For{$j = 1, 2, \dots$}
\State take every industry state $s$ with $n(s) \le \Nbar$ \Comment{all states}
\State read the rivals' and the entrant's decisions at $s$ from the table $\alpha^{j-1}$ \Comment{policies}
\State compute $W(0 \mid \cdot)$ and $W(1 \mid \cdot)$ by equation~\eqref{eq:W} from $V^{j-1}$, summing over all joint outcomes of the rivals \Comment{expectations: exact sums}
\State compute $x^j$ and $\chi^j$ by equations~\eqref{eq:x} and~\eqref{eq:chi}, $V^j$ by equation~\eqref{eq:bellman} and $\lambda^j$ by equations~\eqref{eq:Ve} and~\eqref{eq:lambda}; store them \Comment{table update}
\State \textbf{stop} when no value changes by more than the tolerance
\EndFor
\end{algorithmic}
\end{algorithm}

This conventional computational method faces two bottlenecks: the size of the state space and the number of successor states over which each expectation is computed (i.e. the transition kernel). Both grow rapidly with the number of firms and suffer from the curse of dimensionality \citep{doraszelskipakes2007}. In the quality ladder model, even after exploiting symmetry and anonymity, the set $S$ of industry states has $|S|=\binom{\Nbar + K}{K}$ elements, 177,100 at $\Nbar = 6$ and rapidly increases to approximately $2.0 \times 10^{7}$ at $\Nbar = 10$ with $K = 19$ levels. At each incumbent state, evaluating equation~\eqref{eq:W} requires summing over $\prod_{l=1}^K(s_{-i,l}^x+1)$ joint rival outcomes for each of the two own innovation outcomes and two realizations of the common shock. Even with this binomial aggregation, the number of continuation-value summands per iteration is bounded by
\[
4K\binom{\Nbar+2K-1}{2K},
\]
which equals $7.3\times10^7$ at $\Nbar=6$ and $1.0\times10^{11}$ at $\Nbar=10$ when $K=19$.

Table~\ref{tab:pmconvtime} reports the time required to compute an MPE using conventional Gauss--Jacobi fixed-point iterations, parallelized across 48 CPU threads on a Colab G4. Despite advances in computing power, solution time rises sharply with market size. At $M=5$, with at most six firms, computing an equilibrium takes only 8.9 seconds. At $M=15$, with at most ten firms, it takes 2.3 hours. Extrapolating from timed iterations, a market with $M=20$ and at most 13 firms would require 16--17 days to solve. This rapid increase in computational cost severely limits the applicability of the conventional method to larger industries.

\begin{table}[htbp]
\centering
{\small\setlength{\tabcolsep}{13pt}\renewcommand{\arraystretch}{1.1}\sbox0{\begin{tabular}{@{}rrrcr@{}l@{}}
\toprule
& & & Average & \multicolumn{2}{c@{}}{Time to}\\
$M$ & $\Nbar$ & States & firms & \multicolumn{2}{c@{}}{convergence}\\
\midrule
5 & 6 & 177,100 & 3.42 & 8.9 s &\\
10 & 8 & $2.2 \times 10^{6}$ & 5.86 & 2.8 min &\\
15 & 10 & $2.0 \times 10^{7}$ & 8.00 & 2.3 h &\\
16 & 11 & $5.5 \times 10^{7}$ & -- & 13 h & $^{a}$\\
20 & 13 & $3.5 \times 10^{8}$ & -- & 16--17 days & $^{a}$\\
\bottomrule
\end{tabular}}\usebox0\\[1mm]
\parbox{\wd0}{\footnotesize\raggedright Colab G4 CPU, 48 threads; exact expectations over all states. $^{a}$Extrapolated from timed iterations.}}
\caption{State-space size and computation time of the conventional method by market size.}\label{tab:pmconvtime}
\end{table}

\subsection{Deep Learning Method for Solving the Model}\label{sec:nn}

Our deep learning method addresses the two computational bottlenecks identified in Section~\ref{sec:conv}. First, deep neural networks (NNs) replace the tabular representation of high-dimensional equilibrium functions and are trained on a \textit{sample} of states rather than updated at every state. Second, expectations are evaluated by Monte Carlo integration over sampled successor states rather than exhaustive summation. Otherwise, we retain the structure of the conventional method: each iteration uses the value and policy functions implied by the current NNs to construct new continuation-value targets and fits the NNs to these targets.\footnote{We choose value function iteration because it works well in our applications and facilitates comparison with the conventional method. Alternative approaches include minimizing the residuals of the first-order conditions or the Bellman equation \citep{azinovicgaegaufscheidegger2022, paynerebeiyang2025}, or maximizing lifetime utility along simulated paths \citep{hanyange2026}.} Both forms of sampling build on the insights of \citet{pakesmcguire2001}. Our contribution is to move from pointwise updates of equilibrium values and policies to learning their underlying functional structure. By sharing information across states, deep NNs allow us to achieve substantial computational gains while retaining the equilibrium discipline of the conventional approach.

\paragraph{Neural network parameterization.} For the quality ladder model of Section~\ref{sec:env}, we parameterize the continuation value following an unsuccessful innovation and the incremental value of a successful innovation:
\begin{equation}\label{eq:Wnn}
W(0\mid\omega,s) \approx\What^0(\omega,s;\nnp), \qquad \Delta W(\omega,s) \approx\Delta\What(\omega,s;\nnp),
\end{equation}
where $\nnp$ collects the parameters of the two NNs.

This parameterization allows us to recover the value and policy functions from the model's economic structure rather than approximating them separately. Optimal investment conditional on staying, $\hat x(\omega,s)$, follows directly from equation~\eqref{eq:x}. Define the net continuation value from staying as
\begin{equation}\label{eq:Chat}
\widehat C(\omega,s) = -\hat x(\omega,s) +\beta\Big[ \What^0(\omega,s;\nnp) +\rho(\hat x(\omega,s))\Delta\What(\omega,s;\nnp) \Big].
\end{equation}

We recover the exit policy by exploiting symmetry and anonymity. We search over exit configurations, progressively including incumbents from the highest to the lowest quality level. For each candidate, the post-exit industry state is $s_l^x=(1-\hat\chi(l,s))s_l$, and the surviving rival counts for a firm at quality level $l$ are $s_{-i,\hat\chi}^x=s^x-(1-\hat\chi(l,s))e_l$. We check whether
\begin{equation}\label{eq:exitnn}
\hat\chi(l,s) = \Ind\Big\{ \pi(l,s_{-i,\hat\chi}^x) +\widehat C(l,s)\leq\phi \Big\}, \qquad \forall l:s_l>0.
\end{equation}
Among the configurations satisfying these conditions, we select the one with the largest number of surviving incumbents. Given the resulting exit policy, the incumbent value follows from
\begin{equation}\label{eq:Vhat}
\Vhat(\omega,s) = \max\Big\{ \phi,\, \pi(\omega,s_{-i,\hat\chi}^x)+\widehat C(\omega,s) \Big\}.
\end{equation}
where $s_{-i,\hat\chi}^x$ denotes the surviving rival counts.

\paragraph{Monte Carlo integration.} We evaluate the entrant's and incumbents' continuation values by sampling from the transition kernel. Given the incumbent policies, we first evaluate the value of entry at the post-exit state $\sx$:
\begin{equation}\label{eq:Venn}
\widehat V^e(\sx) = \frac{\beta}{R_e}\sum_{r=1}^{R_e} \Vhat(\omega^e-\zeta_r,s'^{e,r}),
\end{equation}
where $s'^{e,r}$ is a successor industry state simulated conditional on entry, using the investment policies of the surviving incumbents. The entry decision $\hat\lambda$ then follows from equation~\eqref{eq:lambda}.

Given the incumbent and entry policies implied by $\nnp^{j-1}$, we construct the training targets for iteration $j$:
\begin{align}
\widetilde W^{0,j}(\omega,s) &= \frac{1}{R}\sum_{r=1}^{R} \Vhat^{j-1}\big(\omega-\zeta_r,s'_{r,0}\big), \label{eq:targetW0}\\
\Delta\widetilde W^{j}(\omega,s) &= \frac{1}{R}\sum_{r=1}^{R} \Big[ \Vhat^{j-1}\big(\omega+1-\zeta_r,s'_{r,1}\big) - \Vhat^{j-1}\big(\omega-\zeta_r,s'_{r,0}\big) \Big]. \label{eq:targetDW}
\end{align}
Here $s'_{r,\nu}$ is the simulated successor industry state conditional on the focal firm staying and its innovation outcome being $\nu$. We use common random numbers for the two innovation outcomes to reduce the simulation variance of $\Delta\widetilde W^j$. Both targets replace the exact summation in equation~\eqref{eq:W}.

\paragraph{Training and updating.} Let $\mathcal T_j$ denote the sample of incumbent states in iteration $j$. Holding the training targets fixed, we update the NN parameters by minimizing the squared prediction errors:
\begin{equation}\label{eq:fit}
\begin{aligned}
\mathcal L_j(\nnp) =\frac{1}{|\mathcal T_j|} \sum_{(\omega,s)\in\mathcal T_j} \Big\{& \big[\What^0(\omega,s;\nnp) -\widetilde W^{0,j}(\omega,s)\big]^2\\
&+ \big[\Delta\What(\omega,s;\nnp) -\Delta\widetilde W^j(\omega,s)\big]^2 \Big\}.
\end{aligned}
\end{equation}
Starting from $\nnp^{j-1}$, we take gradient steps on $\mathcal L_j$ to obtain $\nnp^j$.

A key advantage of the NN representation is that continuation values can be evaluated at any simulated successor state, including states outside the training sample. Algorithm~\ref{alg:nn} summarizes the method. Relative to Algorithm~\ref{alg:conv}, its three main departures are sampling training states rather than enumerating the state space, evaluating expectations by simulation rather than exact summation, and updating the NNs by supervised learning rather than updating a table.

\begin{algorithm}[!ht]
\caption{The deep learning method for the quality ladder model}\label{alg:nn}
\begin{algorithmic}[1]
\renewcommand{\algorithmicrequire}{\textbf{Input:}}
\renewcommand{\algorithmicensure}{\textbf{Output:}}
\Require NNs $\What^0$ and $\Delta\What$ with initial parameters $\nnp^0$ such that $\What^0=\phi$ and $\Delta\What=0$; $B$ simulated industries; Monte Carlo sample sizes $R_e$ and $R$; learning rates
\Ensure NN parameters $\nnp$ defining $\Vhat$ and $\ahat$
\For{$j=1,2,\dots$}
\State Advance the simulated industries under the current policies and collect training states $\mathcal T_j$ \Comment{state sampling}
\State Recover $\hat x$ and $\hat\chi$ from $\nnp^{j-1}$ and compute $\hat\lambda$ using equation~\eqref{eq:Venn} \Comment{policies}
\State Construct the targets $\widetilde W^{0,j}$ and $\Delta\widetilde W^j$ using equations~\eqref{eq:targetW0}--\eqref{eq:targetDW} \Comment{Monte Carlo integration}
\State Take gradient steps on equation~\eqref{eq:fit} from $\nnp^{j-1}$ to obtain $\nnp^j$ \Comment{supervised learning}
\State \textbf{stop} when the prescribed stopping criterion or iteration limit is reached
\EndFor
\end{algorithmic}
\end{algorithm}

We next evaluate the numerical performance and the scalability of the deep learning method proposed here to solve the exact same MPE in \citet{pakesmcguire1994}.

\subsection{Numerical Results and Scalability}

We adopt the parameterization of the base case in \citet{pakesmcguire1994}, supplemented by details from the computational notes of \citet{pakesgowrisankaranmcguire1993}. We replicate their results using the authors' publicly available code, providing a benchmark against which we evaluate the accuracy and scalability of our deep learning method.

\paragraph{Calibration and designs.} We compute the MPE along the market size $M$, with the other primitives in Table~\ref{tab:pmcalib} following the base case of \citet{pakesmcguire1994}.

\begin{table}[htbp]
\centering\footnotesize
\setlength{\tabcolsep}{3.2pt}\renewcommand{\arraystretch}{1.12}
\begin{tabular}{@{}>{\raggedright\arraybackslash}p{3.45cm}ccl@{\hspace{1.2em}}lccl@{}}
\toprule
Parameter & Symbol & Value & Source & Parameter & Symbol & Value & Source\\
\midrule
Discount factor & $\beta$ & 0.925 & PM & Quality levels & $K$ & 19 & PGM\\
Efficiency of investment & $a$ & 3 & PM & Utility of quality & $g(\omega)$ & see note & PGM\\
Unit cost of investment & & 1 & PGM & Marginal cost & $\mathit{mc}$ & 5 & PM\\
Probability that the outside good improves & $\delta$ & 0.7 & PM & Market size & $M$ & 5 & PM\\
Scrap value & $\phi$ & 0.1 & PM & Potential entrants per period & & 1 & PM\\
Entry cost & $\phi^e$ & 0.2 & PM & Entry level & $\omega^e$ & 5 & PM\\
\bottomrule
\end{tabular}
\caption{Primitives of the quality ladder model. Sources: PM, \citet{pakesmcguire1994}; PGM, \citet{pakesgowrisankaranmcguire1993}. Utility of quality: $g(\omega) = 3\omega - 7$ for $\omega \le 6$ and $12 + \ln(2 - e^{19 - 3\omega})$ above.}
\label{tab:pmcalib}
\end{table}

\paragraph{Accuracy measures.}\label{sec:acc}

Following \citet{pakesmcguire2001}, we evaluate the accuracy of the NN solution on states visited by the industry. Let $\mustar$ and $\muhat$ denote the long-run distributions of incumbent firm-periods over state vectors under the benchmark MPE and the NN policies, respectively. For a function $y$ of the state vector with reference function $y^*$, we measure the normalized mean absolute error under distribution $\mu$ as
\begin{equation}\label{eq:H}
H(y,y^*;\mu) = 100\,\frac{\E_\mu|y-y^*|}{\E_\mu|y^*|}.
\end{equation}
This measure expresses the average absolute approximation error as a percentage of the average magnitude of the reference function.

We report $H(\Vhat,V^*;\mu)$ for firm values and $H(\hat x,x^*;\mu)$ for investment. For exit decisions, we report the disagreement rate
\begin{equation}\label{eq:exiterror}
D(\hat\chi,\chi^*;\mu) = 100\,\E_\mu|\hat\chi-\chi^*|,
\end{equation}
which measures the percentage of firm-periods in which the NN and benchmark exit policies differ. We evaluate these measures under both $\mustar$ and $\muhat$, thereby assessing approximation accuracy along the industry paths generated by either solution.

These measures assess accuracy relative to the conventional solution but do not independently establish whether the NN policies constitute an MPE. Moreover, the benchmark becomes unavailable as the industry grows beyond the computational capacity of the conventional method. We therefore introduce two additional measures of equilibrium accuracy: the Bellman residual and the gain from a unilateral deviation.

Given the value and policy functions $(\Vhat,\ahat)$ implied by the NNs, we evaluate the Bellman operator
\begin{equation*}\label{eq:Bvalidation}
\begin{aligned}
\cB(\Vhat;\ahat)(\omega,s) =\max\Big\{\phi,\ & \pi(\omega,s_{-i,\hat\chi}^x) +\max_{x\geq0}\Big[ -x+\beta\big( W^0(\omega,s;\Vhat,\ahat) +\rho(x)\Delta W(\omega,s;\Vhat,\ahat) \big)\Big]\Big\},
\end{aligned}
\end{equation*}
where $W^0(\cdot;\Vhat,\ahat)$ and $\Delta W(\cdot;\Vhat,\ahat)$ are evaluated using equations~\eqref{eq:targetW0} and~\eqref{eq:targetDW} with an independent, larger sample of successor states. We report the normalized mean absolute Bellman residual $H(\cB(\Vhat;\ahat),\Vhat;\muhat)$.

To distinguish approximation errors in the value function from suboptimality of the policies, we also measure what an incumbent gains by deviating from the NN policies while its rivals follow them. Let $\VBR$ denote the value of its best response, the fixed point of $\cB(\cdot;\ahat)$. Let $\Vpol$ denote the value of following the NN policies, the fixed point of the policy evaluation operator $\cB^{\ahat}$, which evaluates the Bellman equation \textit{without} reoptimizing the focal incumbent's decisions. We report the normalized average gain, or exploitability,
\begin{equation*}\label{eq:deviationgain}
H(\VBR,\Vpol;\muhat) = 100\, \frac{ \E_{\muhat}[\VBR-\Vpol] }{ \E_{\muhat}|\Vpol| }.
\end{equation*}
This measure complements the Bellman residual by directly assessing the optimality of the NN policies, and it is zero in an MPE. Up to $M=15$ we compute both values on all industry states. In larger markets we estimate the gain by simulating a deviation. Neither measure requires the benchmark MPE.

\paragraph{Computational performance and scalability}

\begin{figure}[htbp!]
\centering
\includegraphics{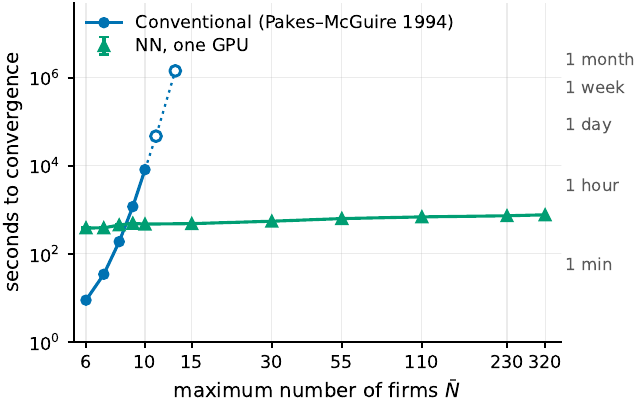}
\caption{Time to convergence against the maximum number of firms $\Nbar$.}\label{fig:pmtimenbar}
\end{figure}

Figure~\ref{fig:pmtimenbar} compares the time to convergence of the conventional and deep learning methods as the consumer market size $M$ increases. Both methods are implemented on Google Colab G4 machines, using 48 CPU threads for the conventional method and one NVIDIA RTX PRO 6000 GPU for the deep learning method. For the conventional method, convergence is achieved when the largest absolute change in firm values between successive iterations falls below $10^{-5}$. For the deep learning method, we progressively reduce the learning rate and terminate when the Bellman residual on a set of test states ceases to improve at the minimum learning rate of $10^{-5}$.

For small industries, the conventional method is faster. Its computational cost, however, increases steeply with the maximum number of firms. The time to convergence rises from 8.9 seconds at $\Nbar=6$ to 2.3 hours at $\Nbar=10$, and is projected to reach 16--17 days at $\Nbar=13$, with memory requirements exceeding the capacity of our machine.

In contrast, the time to convergence of the deep learning method remains remarkably stable across market sizes. All reported NN solutions, with $\Nbar$ ranging from 6 to 320, take between 6.0 and 12.9 minutes on a single GPU. The deep learning method becomes faster than the conventional method at $\Nbar=9$, and its computational advantage grows rapidly with industry size. The scalability of the deep learning method enables us to solve dynamic oligopoly models with hundreds of firms on readily accessible computing infrastructure.

\paragraph{Results and accuracy}

Table~\ref{tab:pmaccuracy} reports the accuracy of the NN solutions as we increase market size $M$ and, consequently, the number of firms the industry supports. For market sizes up to $M=15$, we compare the NN solutions with the conventional solutions. For larger markets, where the conventional method becomes computationally infeasible, we assess accuracy using the Bellman residual and Exploitability.

When the conventional solution is available, the NN solutions approximate equilibrium values and policies with remarkable accuracy. The normalized mean absolute errors in firm values and investment are at most 0.20 and 0.19 percent, respectively. Exit decisions are nearly identical: the NN and conventional policies differ in at most 0.021 percent of simulated states.

More importantly, equilibrium accuracy does not deteriorate systematically as the industry grows. The normalized Bellman residual ranges from 0.013 to 0.065 percent across all market sizes. As $M$ increases from 20 to 800, the average number of firms increases from 10.13 to 209.39, yet the Bellman residual falls from 0.040 to 0.020 percent. Exploitability is also negligible, remaining below $3.3\times10^{-4}$ percent of average firm value at every market size in Table~\ref{tab:pmaccuracy}.

Taken together, the NN method achieves benchmark-level accuracy in small industries and maintains low measured equilibrium errors at substantially larger scales, with little increase in observed computation time.

\begin{table}[htbp]
\centering
{\small\setlength{\tabcolsep}{4pt}\renewcommand{\arraystretch}{1.12}
\begin{tabular*}{\linewidth}{@{\extracolsep{\fill}}rrrccccc@{}}
\toprule
& & & \multicolumn{3}{c}{Gaps with conventional solution (\%)} & Relative Bellman & Exploitability\\
\cmidrule(lr){4-6}
$M$ & $\Nbar$ & \# Firms & value $V$ & investment $x$ & exit $\chi$ & residual (\%) & (\%)\\
\midrule
5 & 6 & 3.42 & 0.077 & 0.19 & 0 & 0.044 & $3.2 \times 10^{-4}$\\
10 & 8 & 5.86 & 0.13 & 0.18 & $1.7 \times 10^{-4}$ & 0.058 & $2.2 \times 10^{-4}$\\
13 & 9 & 7.16 & 0.20 & 0.16 & $1.4 \times 10^{-2}$ & 0.065 & $1.6 \times 10^{-4}$\\
15 & 10 & 8.02 & 0.11 & 0.12 & $2.1 \times 10^{-2}$ & 0.042 & $0.97 \times 10^{-4}$\\
20 & 15 & 10.13 & -- & -- & -- & 0.040 & $0.71 \times 10^{-4}$\\
50 & 30 & 21.53 & -- & -- & -- & 0.026 & $1.2 \times 10^{-4}$\\
100 & 55 & 37.90 & -- & -- & -- & 0.023 & $2.3 \times 10^{-4}$\\
200 & 110 & 67.04 & -- & -- & -- & 0.013 & $0.74 \times 10^{-4}$\\
500 & 230 & 142.61 & -- & -- & -- & 0.019 & $2.1 \times 10^{-4}$\\
800 & 320 & 209.39 & -- & -- & -- & 0.020 & $3.2 \times 10^{-4}$\\
\bottomrule
\end{tabular*}}
\caption{Accuracy of the NN solutions by market size $M$.}\label{tab:pmaccuracy}
\end{table}

\paragraph{Extensions.}

We have so far focused on the seminal quality ladder model of \citet{pakesmcguire1994}. As the general framework in Section~\ref{sec:env} makes clear, however, the deep learning method extends well beyond this setting. Individual states can capture product quality, productive capacity, or other dimensions of firm heterogeneity. The method also accommodates discrete choices, such as entry, exit, and capacity adjustment, with private action-specific shocks, as commonly specified in empirical models of industry dynamics. When continuous choices do not admit closed-form solutions, neural networks can be used to approximate the policy functions directly. As we demonstrate in the following applications, the method provides a unified computational framework for dynamic oligopoly models with a broad range of competitive conduct, discrete and continuous decisions, and aggregate uncertainty.

\section{Alternative Equilibrium and Computational Methods}\label{sec:alt}

In this section, we contrast our approach with an alternative equilibrium concept, moment-based Markov equilibrium (MME), which offers a computationally tractable framework for empirical industrial organization. This alternative equilibrium concept was introduced by \citet{ifrachweintraub2017} and is also motivated by the two key computational bottlenecks we described in Section~\ref{sec:canonical}. Instead of attempting to approximate the MPE directly, as we propose, the authors restrict the information on which firms condition their decisions, thereby substantially reducing the dimensionality of the state space relevant to individual firms' optimal decision-making. We first briefly introduce the key idea of this alternative equilibrium concept and its computational procedures in Section~\ref{sec:mme} and then compare its performance with that of the deep learning method in Section~\ref{sec:comparison_mme}.

\subsection{Moment-Based Markov Equilibrium}\label{sec:mme}

\paragraph{Setting.} Consider again an industry with $\Nbar$ firms in discrete time over an infinite horizon, with discount factor $\beta\in(0,1)$. The general framework of \citet{ifrachweintraub2017} builds on the Ericson--Pakes framework and allows for entry, exit, and aggregate shocks. However, their illustrative quality ladder model abstracts from entry, exit, and aggregate shocks, so the number of firms remains fixed at $\Nbar$.

Each firm $i$ has a quality level $\omega_i\in\{1,\dots,K\}$. As in Section~\ref{sec:env}, the industry state $s=(s_1,\dots,s_K)$ counts the firms at each level, $s_{-i}=s-e_{\omega_i}$ counts firm $i$'s rivals, and $(\omega_i,s)$ is its full state vector. Strategies are symmetric and anonymous.

Since much of their quality ladder model is adapted from the work of \citet{pakesmcguire1994}, we do not repeat the common elements here. Two additional differences are worth noting. First, the product market features a different specification of consumer utility. Consumer $j$ obtains utility
\[
u_{ij}=\alpha_1\log(\omega_i) +\alpha_2\log(Y-p_i)+\epsilon_{ij}
\]
from purchasing firm $i$'s product, where $Y$ denotes consumer income and $\epsilon_{ij}$ is a type-I extreme value taste shock. Second, while the investment technology is essentially the same as in \citet{pakesmcguire1994}, depreciation shocks are idiosyncratic rather than common across firms. Specifically, $\zeta_i\sim \operatorname{Bernoulli}(\delta)$ is independently distributed across firms and periods.

\paragraph{State space reduction.} The key departure of MME from MPE is to partition firms into ``dominant'' and ``fringe'' firms and restrict the information firms use about the latter. Let $\mathcal D_t$ and $\mathcal F_t$ be the sets of dominant and fringe firms in period $t$, respectively. A fringe firm becomes dominant when its quality reaches a threshold $\bar\omega$ and one of the $\bar D$ dominant firm slots is vacant.\footnote{If all dominant firm slots are taken, a fringe firm at level $\bar\omega - 1$ remains there even if the investment succeeds.} A dominant firm that falls below $\bar\omega$ rejoins the fringe at level $\bar\omega-1$. At most one fringe firm can become dominant in each period.

The state $d\in(\{\bar\omega,\dots,K\}\cup\{\varnothing\})^{\bar D}$ lists the quality levels of all dominant firms, with $\varnothing$ denoting a vacant slot. The fringe state $f_t(\omega)$ counts the fringe firms at each level $\omega<\bar\omega$. A fringe moment $\theta_t=\theta(f_t)$, chosen by the researcher, summarizes the information about fringe firms. This is the key assumption underlying the state space reduction. In the quality ladder model, instead of keeping track of the entire fringe distribution $f_t$, the authors assume that firms use only
\[
\theta_t=\sum_{\omega<\bar\omega} \omega^{\alpha_1}f_t(\omega),
\]
which, with $\alpha_1=1$, is the sum of the quality levels of fringe firms. The choice of $\theta_t$ is motivated by the functional form of the static payoff function. In this case, under logit demand and the assumption that fringe firms have negligible market power, this moment summarizes their effect on market shares. The moment-based industry state is then $\hat s=(d,\theta)$, and moment-based strategies $x(\omega_i,\hat s)$ condition only on the firm's own quality level and $\hat s$.

\paragraph{Perceived transition kernel.} The process $(\omega_i,\hat s)$ is generally not Markov. Firms at different quality levels invest different amounts, so two fringe distributions with the same moment need not imply the same distribution of next period's moment. Firms therefore use a \textit{perceived} transition kernel. Assuming that transitions between the two tiers are independent of changes in the fringe moment, the authors specify the kernel as
\begin{equation}\label{eq:iwkernel}
\begin{aligned}
\hat P[\omega',\hat s'\mid\omega,\hat s] ={}&P[\omega',d'\mid\omega,\hat s]\, \hat P[\theta'\mid\hat s]\\
&\times
\begin{cases}
\hat P[(f\to d)\mid\hat s] &\text{if a fringe rival becomes dominant},\\
1-\hat P[(f\to d)\mid\hat s] &\text{otherwise}.
\end{cases}
\end{aligned}
\end{equation}
The first term captures the transition probabilities of the firm's own state and those of its current dominant rivals, given their investment strategies. The second term is the perceived law of motion of the fringe moment. The last term accounts for the perceived probability that a fringe rival becomes dominant and is omitted when all dominant firm slots are full.

The perceived probability $\hat P[\theta'\mid\hat s]$ is given by the long-run frequency of transitions observed under the equilibrium strategies,
\begin{equation}\label{eq:iwobs}
\hat P[\theta'\mid\hat s] = \limsup_{T\to\infty} \frac{ \sum_{t=1}^T \Ind\{\hat s_t=\hat s,\ \theta_{t+1}=\theta'\} }{ \sum_{t=1}^T \Ind\{\hat s_t=\hat s\} },
\end{equation}
at each $\hat s$ in the recurrent class $\cR$ of moment-based states. The perceived probability of a fringe rival becoming dominant is defined analogously.

Given the perceived transition kernel, a firm's value satisfies
\begin{equation}\label{eq:iwmmebellman}
\begin{aligned}
V^{\mathrm{MME}}(\omega,\hat s) ={}&\pi^{\mathrm{MME}}(\omega,\hat s) +\max_{x\geq0}\Big\{-cx\\
&+\beta\Big[(1-\rho(x)) W^{\mathrm{MME}}(0\mid\omega,\hat s) +\rho(x)W^{\mathrm{MME}}(1\mid\omega,\hat s) \Big]\Big\},
\end{aligned}
\end{equation}
where $c$ is the marginal cost of investment and $W^{\mathrm{MME}}(\nu\mid\omega,\hat s) =\E_{\hat P}[V^{\mathrm{MME}}(\omega',\hat s') \mid\omega,\hat s,\nu]$. Optimal investment $x^{\mathrm{MME}}$ follows the familiar closed-form solution, adjusted for the marginal investment cost $c$.

\begin{definition}[Moment-based Markov equilibrium]\label{def:mme}
A moment-based Markov equilibrium (MME) is a pair $(V^{\mathrm{MME}},x^{\mathrm{MME}})$ of a value function and a moment-based strategy such that, given the perceived transition kernel $\hat P$, $V^{\mathrm{MME}}$ solves equation~\eqref{eq:iwmmebellman} and $x^{\mathrm{MME}}$ attains the maximum at every state $(\omega,\hat s)$. The perceived transition kernel $\hat P$ satisfies equation~\eqref{eq:iwkernel}, with the transition probabilities of $\theta'$ and the event $(f\to d)$ given by their long-run frequencies under $x^{\mathrm{MME}}$ on $\cR$, as in equation~\eqref{eq:iwobs}.
\end{definition}

This alternative equilibrium concept is attractive from a computational perspective. As the number of firms grows, the dimensionality of the moment-based industry state remains bounded by the number of dominant firm slots $\bar D$ and the number of moments used to summarize the fringe distribution. In particular, additional fringe firms affect the industry's moment-based state only through their contribution to the aggregate moments, without introducing additional state variables. The computational gains extend to the evaluation of continuation values. Instead of integrating over the joint investment and depreciation outcomes of all rivals, firms integrate over the transitions of dominant rivals and the perceived evolution of the fringe moment. Both sources of the curse of dimensionality identified in Section~\ref{sec:conv} are therefore substantially alleviated.

These computational gains, however, come at the cost of a loss of information about the distribution of fringe firms. Even the chosen moments are sufficient to summarize the effect of fringe firms on current operating profits, they are generally not sufficient to predict the future evolution of the industry. A dominant firm's incentive to invest in response to potential competition would differ substantially across two equal summary moments under the full information. As a result, the accuracy of MME as an approximation to the MPE depends on the choice of moments and the number of dominant firm slots. We next use the deep learning method to evaluate some of these tradeoffs.

\subsection{Comparison with the Deep Learning Method}
\label{sec:comparison_mme}

We now compare the moment-based Markov equilibrium (MME) with the Markov perfect equilibrium (MPE) under the same parameterization. We adopt the low investment cost specification of \citet{ifrachweintraub2017}. Table~\ref{tab:iwcalib} reports the parameters used in their numerical analysis of the quality ladder model. To examine how the relative performance of the two methods varies with industry size, we extend their numerical experiments to industries with a larger number of firms. We increase market size linearly with the number of firms while keeping the maximum number of dominant firms fixed at three.

\begin{table}[!htbp]
\centering
\small \setlength{\tabcolsep}{12pt}
\renewcommand{\arraystretch}{1.1}
\begin{tabular}{@{}lcc@{}}
\toprule
Parameter & Symbol & Value \\
\midrule
Discount factor & $\beta$ & 0.925 \\
Depreciation probability & $\delta$ & 0.7 \\
Investment efficiency & $a$ & 1 \\
Number of quality levels & $K$ & 9 \\
Unit cost of investment & $c$ & 0.65 \\
Market size & $M$ & $5\Nbar+30$ \\
Weights on quality and residual income & $\alpha_1,\alpha_2$ & $1,\ 0.5$ \\
Consumer income & $Y$ & 1 \\
Marginal production cost & $\mathit{mc}$ & 0.5 \\
\midrule
Number of dominant firm slots & $\bar D$ & 3 \\
Quality threshold for dominance & $\bar\omega$ & $\begin{cases} 6 & \Nbar<10,\\ 9 & \Nbar\geq10. \end{cases}$ \\
\bottomrule
\end{tabular}
\caption{Parameterization of the quality ladder model for MME comparison.}
\label{tab:iwcalib}

\medskip
\begin{minipage}{0.85\linewidth}
\footnotesize
\textit{Notes:} The parameterization follows \citet{ifrachweintraub2017}, Table~1, footnote~20, and Section~6.3. We extend their market sizes for $\Nbar=5,6,7$ linearly to larger industries and raise the quality threshold for dominance from 6 to 9 for $\Nbar\geq10$.
\end{minipage}
\end{table}

\paragraph{Accuracy in small industries.} \citet{ifrachweintraub2017} document differences in aggregate investment and welfare between MME and MPE in industries with five to seven firms. We extend their comparison to individual firms' value and investment policy functions. Table~\ref{tab:iwexact} reports the accuracy of both the MME and NN solutions relative to the MPE computed using the conventional method, averaged across industries with five to eight firms.

The differences between MME and MPE are non-trivial. On average, the MME value and investment policy functions deviate from their MPE counterparts by 16 and 29 percent, respectively. The corresponding errors under the NN method are only 0.066 and 0.18 percent, similar to those in Section \ref{sec:canonical}. The differences are equally pronounced when we examine equilibrium accuracy. The average Bellman residual falls from 1.7 percent under MME to 0.027 percent under the NN solution, and the gains from unilateral deviations fall from 2.2 percent to $1.2\times10^{-4}$ percent.

These results suggest that the relatively small differences in aggregate economic outcomes documented by \citet{ifrachweintraub2017} can mask substantial differences in firms' values and investment incentives. In industries with a relatively small number of firms, the information lost in aggregating the fringe distribution can have economically meaningful consequences for firms' dynamic decisions.

\begin{table}[!htbp]
\centering
\small \setlength{\tabcolsep}{9pt}
\renewcommand{\arraystretch}{1.15}
\begin{tabular}{@{}lcccc@{}}
\toprule
& \multicolumn{2}{c}{Gaps with MPE (\%)} & Bellman & Exploitability \\
\cmidrule(lr){2-3}
Method & Value & Investment & residual (\%) & (\%) \\
\midrule
MME & 16 & 29 & 1.7 & 2.2 \\
NN & 0.066 & 0.18 & 0.027 & $1.2\times10^{-4}$ \\
\bottomrule
\end{tabular}
\caption{Accuracy of MME and NN solutions in the quality ladder model, $\Nbar=5$ to 8.}
\label{tab:iwexact}

\medskip
\begin{minipage}{0.85\linewidth}
\footnotesize
\textit{Notes:} All entries are percentages averaged across the four market sizes. The MME specification uses $\bar D=3$ and $\bar\omega=6$. The benchmark MPE is computed using the conventional method.
\end{minipage}
\end{table}

\paragraph{Accuracy in large industries.} An important question, then, is whether the differences between MME and MPE diminish as the number of firms increases. Indeed, \citet[p.~1129]{ifrachweintraub2017} conjecture that MME may provide a better approximation to MPE in larger industries, as individual fringe firms have weaker incentives to invest strategically to deter their rivals' growth. However, as they acknowledge, ``Unfortunately, we cannot test this hypothesis because we cannot compute MPE for larger industries.''

\begin{figure}[!htbp]
\centering
\includegraphics{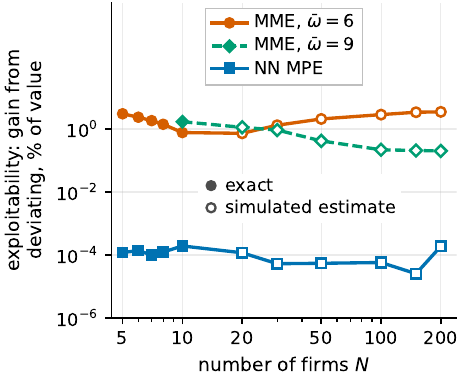}
\caption{Exploitability $H(\VBR, \Vpol; \muhat)$, in percent of value against the number of firms $N$. \medskip}
\begin{minipage}{0.85\linewidth}
\footnotesize
\textit{Notes:} MME with $\bar\omega = 6$ ($N = 5$ to 200), MME with $\bar\omega = 9$ ($N = 10$ to 200) and MPE solved with the NN method. Filled markers: exact ($N \le 10$). Open markers: estimates based on simulated industry paths.
\end{minipage}
\label{fig:iwdelta}
\end{figure}

The scalability of our deep learning method now allows us to revisit this question. We extend their numerical experiments to industries with substantially more firms and examine how the relative accuracy of the two solutions evolves with industry size. Figure~\ref{fig:iwdelta} reports the average gain from a unilateral deviation, or exploitability. For smaller industries ($\Nbar\leq10$), we compute the average using the exact ergodic distribution of industry states. For larger industries, we estimate the average using a sample of states from simulated industry paths.

We report two specifications of MME. The orange line retains the parameterization of \citet{ifrachweintraub2017}, with a quality threshold of $\bar\omega=6$ and at most three dominant firms. However, as we show below, allowing only three firms to reach or exceed a relatively modest quality threshold of $\bar\omega=6$ substantially limits the scope for quality improvements among fringe firms as the industry grows. We therefore also report an alternative specification, represented by the green line, in which we raise the threshold to $\bar\omega=9$. We view this specification as more appropriate for larger industries if we wish to keep the number of dominant firm slots fixed.

Interestingly, exploitability under MME remains consistently above that of our NN approximation to MPE (blue line), even as the number of firms reaches 200. The specification with $\bar\omega=9$ performs better, with exploitability of $0.69$ percent, about one-third of that under $\bar\omega=6$. In both cases, however, exploitability remains several orders of magnitude higher than the $1.9\times10^{-4}$ percent achieved by our NN approximation to MPE. In other words, the distance of the MME to MPE does not vanish when the number of firms grows large.

\begin{figure}[htbp]
\centering
\begin{subfigure}[b]{0.49\textwidth}
\centering
\includegraphics{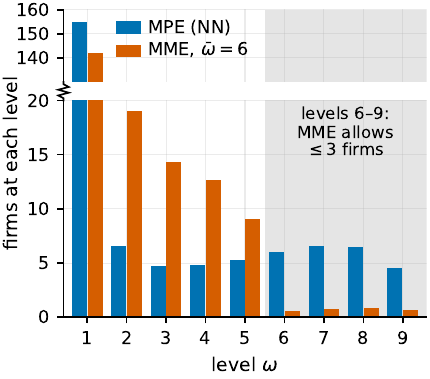}
\caption{quality ladder, $\bar\omega = 6$}
\end{subfigure}\hfill
\begin{subfigure}[b]{0.49\textwidth}
\centering
\includegraphics{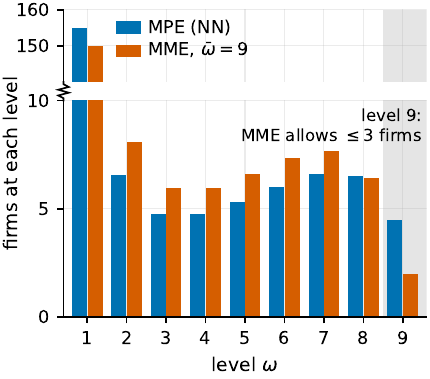}
\caption{quality ladder, $\bar\omega = 9$}
\end{subfigure}
\caption{Firms at each level $\omega$: MPE (NN) and MME with $\bar\omega = 6$ and $\bar\omega = 9$.}
\label{fig:iwsizes6}
\end{figure}

What explains the persistent gap between MME and MPE? Figure~\ref{fig:iwsizes6} plots the ergodic distribution of firm quality levels for both $\bar\omega=6$ and $\bar\omega=9$. There are two important takeaways. First, the left panel shows that, as the industry grows, the combination of a limit of three dominant firms and a quality threshold of $\bar\omega=6$ becomes highly restrictive. This highlights the importance of choosing the ``right'' set of dominant firms. However, without the ability to approximate MPE in large industries, we have little guidance on how to choose these key parameters. Second, the right panel illustrates a more fundamental difficulty with MME. Even with a more reasonable threshold of $\bar\omega=9$, the presence of firms of intermediate quality makes the shape of the quality distribution informative about future competition. Despite the large number of low-quality competitors that can genuinely be regarded as fringe firms, failing to track intermediate- quality rivals individually appears to entail a substantial loss of information relevant to the strategic decisions of leading firms.

Overall, we find that while moment-based Markov equilibrium offers a tractable and practical approach to modeling large industries, the loss of information associated with state space reduction can lead to suboptimal investment decisions, even in industries with hundreds of firms. Our deep learning method provides a computationally feasible alternative that preserves the full-information structure of MPE. It also complements the MME approach by providing a benchmark for assessing its accuracy and guiding the choice of fringe moments, dominance thresholds, and the number of dominant firms to track individually.

\section{Empirical Application: Revisit \texorpdfstring{\citet{fowliereguantryan2016}}{Fowlie et al. (2016)}}

We now turn to an empirical application of our deep learning method. In contrast to the quality ladder models studied in the previous two sections, this application features continuous firm-level state variables, discrete and continuous decisions, and private payoff shocks, all of which are common in recent empirical models of industry dynamics.

There has been considerable interest in understanding the economic consequences of carbon pricing. In an industry characterized by imperfect competition and international trade, carbon pricing interacts with two other sources of distortion. First, firms with market power already restrict output, and a carbon price may exacerbate the resulting distortion. Second, when imports are exempt from domestic carbon regulation, production and the associated emissions may shift abroad, a phenomenon commonly referred to as carbon leakage.

\citet{fowliereguantryan2016} study these forces in the U.S. cement industry. Each regional market consists of a small number of large firms that interact strategically in their capacity investment decisions. The authors estimate a dynamic oligopoly model within the general framework of Section~\ref{sec:env} and use it to evaluate alternative carbon pricing policies. Computational constraints, however, limit their analysis to 16 of the 20 regional markets, each with at most five firm slots. The four remaining markets, Atlanta, Baltimore, Los Angeles, and San Antonio, each have six firm slots and collectively account for approximately 32 percent of total industry capacity. Our deep learning method allows us to compute equilibria in these remaining markets. We examine how incorporating these markets affects the estimated welfare costs of carbon pricing and the relative ranking of alternative policies.

\subsection{Model Setup and Parameterization} \label{sec:cement_model}

\paragraph{Setting.} High transportation costs segment the U.S. cement industry into regional markets. Each constitutes a separate dynamic game within the framework of Section~\ref{sec:env}. Each incumbent firm $i$ has a productive capacity $\omega_i$, measured in tons of cement per year, and a kiln with an emission rate $e_i$, measured in tons of CO$_2$ per ton of cement. Its state vector is thus $(\omega_i,e_i,s_{-i})$, where $s_{-i}$ collects the states of its rivals. There is no aggregate state.

Capacity is continuous, ranging from 200 thousand tons to a market-specific upper bound, and evolves based on firm's investment decisions. Kilns come in three types, wet, dry, and frontier, in descending order of emission intensity. Incumbents retain their kiln technology throughout their lifetime, while entrants adopt the frontier technology.

\paragraph{Product market and carbon policies.} Cement is a homogeneous good. At price $p$, market demand is $D(p)=D_0p^{-\eta}$ and competitive import supply is $I(p)=I_0p^{\eta_I}$, with $I_0=0$ in markets without imports. Incumbents compete Cournot subject to their capacity constraints, $q_i\leq\omega_i$. The market-clearing price $p(Q)$ satisfies $D(p)-I(p)=Q$, where $Q=\sum_i q_i$. The cost of producing $q$ tons of cement is
\[
C(q;\omega)=mc\,q+\kappa\max\{q/\omega-\bar u,0\}^2,
\]
where the second term captures the cost of operating above the utilization threshold $\bar u$.

Under a carbon price $\tau$, firm $i$ pays for its emissions net of its free permit allocation $A_i$. Its Cournot equilibrium profit is
\begin{equation}\label{eq:cementprofit}
\pi(\omega_i,e_i,s_{-i}) = \max_{0\leq q\leq\omega_i} \left\{ p\left(q+\sum_{j\ne i}q_j^*\right)q -C(q;\omega_i)-\tau(e_iq-A_i) \right\},
\end{equation}
where $q_j^*$ denotes rival $j$'s equilibrium output.

We consider three carbon policies. Under \emph{auctioning}, firms receive no free permits ($A_i=0$), as under a carbon tax. Under \emph{output-based updating}, firms receive $b$ permits per ton of cement produced ($A_i=bq$), effectively combining a carbon tax with an output subsidy. Under \emph{auctioning with a border tax adjustment} (BTA), imports also face a carbon price, shifting import supply to $I(p-\tau e_I)$, where $e_I$ is the emission rate of imports. The output subsidy mitigates both market power distortions and carbon leakage, while the BTA directly addresses leakage.

\paragraph{Investment, entry and exit.} At the beginning of each year, each incumbent draws a private scrap value $\phi_i$ and decides whether to exit. Continuing incumbents then draw a private fixed adjustment cost $\gamma_i$, while potential entrants draw both $\gamma_i$ and a private entry cost $\phi_i^e$. All draws are independent and normally distributed. Continuing incumbents and potential entrants simultaneously choose their investments and entry decisions. An adjustment of $x_i$ tons costs $\gamma_i+cx_i$, where $c$ is the price per ton at which capacity is bought or sold. Following the original paper, we assume each vacant slot has one potential entrant per year.

All incumbents, including those that have decided to exit, compete in the product market with their beginning-of-period capacity. Entry, exit, and capacity adjustments take effect at the end of each period.

An incumbent's value before observing its private shocks satisfies
\begin{equation}\label{eq:cementbellman}
\begin{aligned}
V(\omega_i,e_i,s_{-i}) ={}&\pi(\omega_i,e_i,s_{-i}) +\E_{\phi_i}\max\Big\{\phi_i,\\
&\E_{\gamma_i}\max\Big[ \beta W(\omega_i\mid\cdot),\ \max_x\big\{ \beta W(\omega_i+x\mid\cdot)-cx-\gamma_i \big\} \Big]\Big\},
\end{aligned}
\end{equation}
where the dot denotes $(\omega_i,e_i,s_{-i})$ and the continuation value with next period's capacity is $W(\omega'\mid\omega_i,e_i,s_{-i}) = \E[V(\omega',e_i,s'_{-i}) \mid\omega_i,e_i,s_{-i}]$. The three nested maximizations correspond to exit, capacity adjustment, and the choice of new capacity.

A potential entrant enters if its expected discounted value net of capacity purchases covers both cost draws,
\begin{equation}\label{eq:cemententry}
V^e(s_{-i}) = \max_x\big\{ \beta W(x\mid\varnothing,s_{-i})-cx \big\} \geq\gamma_i+\phi_i^e,
\end{equation}
where the entrant begins operation with the frontier technology.

\paragraph{Equilibrium.} We compute a symmetric and anonymous MPE as in Definition~\ref{def:mpe}. Conditional on adjustment, optimal investment $x(\omega_i,e_i,s_{-i})$ is independent of the fixed cost draw $\gamma_i$. The probabilities of exit, adjustment, and entry therefore follow from the normal distributions of the private shocks.

\paragraph{Parameterization.} Table~\ref{tab:cementcalib} summarizes the parameterization of the cement model. We use the estimates of \citet{fowliereguantryan2016} and derive marginal cost from their published production cost function $C(q;\omega)$.\footnote{Appendix~\ref{app:cemcode} discusses how the resulting first-order condition differs from the one in the authors' replication code.} We initialize the 20 regional markets with firms' observed capacities in 2005. In 17 markets, the maximum number of firms $\Nbar$ equals the initial number of incumbents. Minneapolis, Salt Lake City, and Seattle each have vacancy for entry.

We set both the carbon price and the social cost of carbon at \$30 per ton of CO$_2$. For a dry kiln, auctioning raises marginal production cost by \$27.90 per ton of cement, or nearly 60\% of the baseline marginal cost of \$46.99. Under output-based updating, the rebate reduces this increase to \$6.42 per ton.

\begin{table}[htbp]
\centering
\small \setlength{\tabcolsep}{4pt}
\renewcommand{\arraystretch}{1.1}
\begin{tabular*}{\linewidth}{@{\extracolsep{\fill}}lcc@{}}
\toprule
Parameter & Symbol & Value \\
\midrule
Demand elasticity (absolute value) & $\eta$ & $2$ \\
Import supply elasticity & $\eta_I$ & $2.5$ \\
Baseline marginal cost (\$ per ton) & $\mathit{mc}$ & $46.99$ \\
Utilization penalty (\$ thousand) & $\kappa$ & $803.65$ \\
Capacity utilization threshold & $\bar u$ & $0.869$ \\
\midrule
Purchase and resale price of capacity (\$ per ton) & $c$ & $170.95$ \\
Fixed adjustment cost (\$ million) & $\gamma_i$ & $\mathcal N(48.5,28.5^2)$ \\
Scrap value (\$ million) & $\phi_i$ & $\mathcal N(-151.8,89.2^2)$ \\
Fixed entry cost (\$ million) & $\phi_i^e$ & $\mathcal N(75.0,27.9^2)$ \\
Firm discount factor & $\beta$ & $0.90$ \\
\midrule
Emission rates of wet, dry, and frontier kilns & $e_i$ & $1.16,\ 0.93,\ 0.81$ \\
Emission rate of imports & $e_I$ & $0.97$ \\
Carbon price (\$ per ton of CO$_2$) & $\tau$ & $30$ \\
Free permits per unit of output under updating & $b$ & $0.716$ \\
Social discount factor & $\beta_S$ & $0.97$ \\
\bottomrule
\end{tabular*}
\caption{Parameterization of the cement model.}
\label{tab:cementcalib}

\begin{minipage}{\linewidth}
\footnotesize\raggedright
\textit{Notes.} We use the estimates in Tables~4 and~7 of \citet{fowliereguantryan2016} and the elasticities used in their counterfactuals. The import emission rate and market-specific demand and import supply intercepts come from their replication package. All dollar amounts are in 2000 dollars. $\mathcal N(\mu,\sigma^2)$ denotes a normal distribution with mean $\mu$ and variance $\sigma^2$. The baseline scrap value excludes proceeds from the sale of installed capacity (Appendix~\ref{app:cemmodel}). Emission rates are in tons of CO$_2$ per ton of cement. We apply the EU benchmark of 0.716 permits per metric ton of clinker directly to modeled output.
\end{minipage}
\end{table}

\subsection{Equilibrium Solution in Large Cement Markets}\label{sec:cemsolution}

\paragraph{Limits of the conventional method.} \citet{fowliereguantryan2016} use value function iteration with five capacity levels per firm and cubic spline interpolation\footnote{Since the number of grids are few, adjacent grid points are at least 550,000 tons apart. This spacing, as we show below, can materially affect the approximation of the policy function.}. As $\Nbar$ rises from 2 to 6, the grid grows from 96 states to between 33,033 and 169,452, depending on the market's mix of kiln types. The maximum number of joint outcomes for rivals rises from 3 to 243 (Table~\ref{tab:cemmarkets}). At $\Nbar=5$, the authors' code reduces the grid points by assigning all firms a dry kiln.

\begin{table}[!htbp]
\centering
{\small\setlength{\tabcolsep}{3pt}\renewcommand{\arraystretch}{1.1}
\begin{tabular*}{\linewidth}{@{\extracolsep{\fill}}ccccccccc@{}}
\toprule
& & & Capacity & Capacity & Mean & Markets with & Grid states & Rival\\
$\Nbar$ & Markets & Firms & (Mt/year) & share (\%) & HHI & imports & ($J=5$) & outcomes\\
\midrule
2 & 1 & 1 & 1.9 & 1.8 & 10{,}000 & 1 & 96 & 3\\
3 & 5 & 13 & 15.2 & 14.4 & 4{,}516 & 3 & 726--1{,}586 & 9\\
4 & 6 & 24 & 28.3 & 26.8 & 3{,}113 & 3 & 3{,}146--10{,}286 & 27\\
5 & 4 & 20 & 26.6 & 25.2 & 2{,}569 & 3 & 11{,}011--46{,}741 & 81\\
6 & 4 & 24 & 33.7 & 31.9 & 2{,}033 & 4 & 33{,}033--169{,}452 & 243\\
\bottomrule
\end{tabular*}}
\caption{Cement markets by number of firm slots $\Nbar$.}\label{tab:cemmarkets}

\medskip
\begin{minipage}{0.95\linewidth}
\footnotesize
\raggedright \textit{Notes.} Firm counts, capacity (million tons per year), and shares of total capacity refer to 2005. The Herfindahl index (HHI) uses firms' capacity shares within each market. Grid sizes vary with the mix of kiln types across markets at five capacity levels per firm ($J=5$). The last column reports $3^{\Nbar-1}$.
\end{minipage}
\end{table}

\paragraph{Deep learning method.} We make three changes to the method of Section~2 to adapt to the setting of \citet{fowliereguantryan2016}. First, optimal capacity has no closed-form solution, so we also train policy NN to predict target capacity and the probabilities of adjustment, exit, and entry. Second, we sum over rivals' outcomes exactly, as the rival outcomes are more tractable with $\bar N$ at most $6$. Third, we fit the value NN to both the level and the slope of firm value with respect to own capacity. Small errors in the slope can cause large errors in target capacity.

The value NN takes the form
\begin{equation}\label{eq:cemnn}
\Vhat(\omega_i,e_i,s_{-i};\nnp) =\Gamma\Big(z_i,\sum_{j\ne i}\psi(z_j)\Big),
\end{equation}
where $z_j$ records capacity, kiln type, and whether slot $j$ is occupied. The vector $\nnp$ collects the parameters of the two networks $\Gamma$ and $\psi$. Summing over rivals makes their order irrelevant \citep{zaheeretal2017}. The policy NN has the same set of inputs. Both networks take capacity as a continuous input, and their parameter counts are independent of $\Nbar$.

\begin{figure}[!htbp]
\centering
\includegraphics{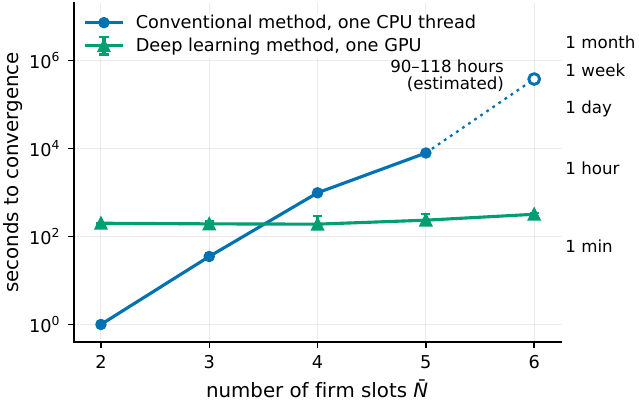}
\caption{Computation time by number of firm slots $\Nbar$.}
\label{fig:cemtime}

\medskip
\begin{minipage}{0.95\linewidth}
\footnotesize\raggedright
\textit{Notes.} We run the authors' code on one CPU thread in one unregulated market per $\Nbar$. The open marker extrapolates Los Angeles runtimes to the iteration limit. For the NNs, we report the median and range by $\Nbar$ over 52 runs on one G4 GPU from random initialization. We record when the training residual on simulated industries stays below 0.1\%.
\end{minipage}
\end{figure}

\paragraph{Computational performance.} Figure~\ref{fig:cemtime} shows that the paper's code takes one second at $\Nbar=2$, 16 minutes at $\Nbar=4$, and 2.2 hours at $\Nbar=5$. In Los Angeles ($\Nbar=6$), we estimate that reaching the limit of 1,500 iterations would take 90--118 hours. On one G4 GPU, the NNs reach the training threshold in three to six minutes. For the reported carbon pricing results, we train longer, with median run times of 51 and 74 minutes at $\Nbar=5$ and 6, respectively.

\paragraph{Accuracy.} We evaluate the accuracy of the computed equilibria over the 30-year simulated paths used to calculate welfare. Since our NN approach accommodates continuous capacity choices, we also compute conventional solutions on finer grids to facilitate a more precise comparison. For the six markets with $\Nbar\leq3$, where such computations remain feasible, we use grids of 9 to 41 points per firm as a common benchmark for both methods (Table~\ref{tab:cemacc}, panel~a).

Across the baseline and all three counterfactual scenarios, the NN solutions closely approximate the finer-grid solutions, with smaller gaps in firm value, target capacity, and adjustment probabilities than the original five-point grid. Reassuringly, the aggregate welfare implications of \citet{fowliereguantryan2016} are relatively insensitive to the grid resolution. Across the three carbon policies, the estimated losses in domestic economic surplus differ from the finer-grid benchmarks by only 1.0--4.6\% on the original five-point grid and 0.3--1.8\% with the NNs.

Panel~(b) of Table~\ref{tab:cemacc} reports the two measures of equilibrium accuracy introduced in Sections~\ref{sec:canonical} and~\ref{sec:alt}. Without regulation, the Bellman residual is below 0.07\% of mean firm value in all 20 markets. At a carbon price of \$30 per ton of CO$_2$, it reaches 1.6\% in New York under the BTA but remains below or equal to 0.18\% in all markets with $\Nbar\geq5$. The average gain from a one-period deviation is at most 0.023\% of mean firm value across all markets and policies. Both measures suggest that our NN method continues to approximate the MPE accurately even in large cement markets with a considerably richer state space.

\begin{table}[!htbp]
\centering
{\small\setlength{\tabcolsep}{2.5pt}\renewcommand{\arraystretch}{1.08}
\begin{tabular*}{\linewidth}{@{\extracolsep{\fill}}lccccccccc@{}}
\multicolumn{10}{@{}l}{(a) Gaps relative to conventional MPE solution on finer grids in markets with $\Nbar \le 3$}\\[2pt]
\toprule
& & \multicolumn{2}{c}{Firm value} & \multicolumn{2}{c}{Target} & \multicolumn{2}{c}{Probability of} & \multicolumn{2}{c}{Gap in}\\
& & \multicolumn{2}{c}{(\%)} & \multicolumn{2}{c}{capacity (\%)} & \multicolumn{2}{c}{adjusting (pp)} & \multicolumn{2}{c}{$\Delta W_1$ (\%)}\\
\cmidrule(lr){3-4}\cmidrule(lr){5-6}\cmidrule(lr){7-8}\cmidrule(l){9-10}
Policy & Markets & $J = 5$ & NN & $J = 5$ & NN & $J = 5$ & NN & $J = 5$ & NN\\
\midrule
No regulation & 6 & 0.58 & 0.29 & 2.2 & 1.5 & 0.54 & 0.14 & -- & -- \\
Auctioning & 6 & 3.4 & 2.1 & 11 & 5.1 & 0.57 & 0.19 & $-$4.4 & $-$0.3\\
Output-based updating & 6 & 1.3 & 0.65 & 4.6 & 3.0 & 0.48 & 0.18 & $-$4.6 & $-$1.8\\
BTA & 4 & 2.8 & 0.88 & 9.3 & 3.5 & 1.03 & 0.21 & $-$1.0 & $-$0.4\\
\bottomrule
\end{tabular*}

\vspace{10pt}

\begin{tabular*}{\linewidth}{@{\extracolsep{\fill}}lccccc@{}}
\multicolumn{6}{@{}l}{(b) Equilibrium accuracy of the NN solutions, all 20 markets (\%)}\\[2pt]
\toprule
& $\Nbar = 2$ & $\Nbar = 3$ & $\Nbar = 4$ & $\Nbar = 5$ & $\Nbar = 6$\\
\midrule
\multicolumn{6}{@{}l}{\emph{Bellman residual}}\\
No regulation, range & 0.021 & 0.013--0.061 & 0.016--0.046 & 0.015--0.068 & 0.017--0.036\\
Carbon price of \$30, range & 0.012--0.047 & 0.023--0.40 & 0.035--1.60 & 0.016--0.18 & 0.017--0.14\\
\addlinespace[2pt]
\multicolumn{6}{@{}l}{\emph{Exploitability: gain from a one-period deviation}}\\
No regulation & $6.2 \times 10^{-5}$ & $5.9 \times 10^{-4}$ & $1.3 \times 10^{-3}$ & $4.1 \times 10^{-4}$ & $5.2 \times 10^{-4}$\\
Carbon price of \$30 & $1.4 \times 10^{-4}$ & $1.0 \times 10^{-2}$ & $2.3 \times 10^{-2}$ & $3.9 \times 10^{-3}$ & $3.0 \times 10^{-3}$\\
\bottomrule
\end{tabular*}}
\caption{Solution accuracy in the cement markets.}\label{tab:cemacc}

\medskip
\begin{minipage}{0.98\linewidth}
\footnotesize
\raggedright \textit{Notes.} Panel~(a) compares the five-point grid ($J=5$) and the NNs for the model in Section~\ref{sec:cement_model}. The first three comparisons report medians across markets. We use $H$ in equation~\eqref{eq:H} for firm value and target capacity and the mean absolute gap in percentage points (pp) for adjustment probabilities. For $W_1$, we express the aggregate gap as a percentage of the benchmark loss. Negative entries indicate larger losses. The BTA row covers the four markets with imports.
\end{minipage}
\end{table}

\subsection{Welfare and Policy Counterfactuals}\label{sec:cemwelfare}

\paragraph{Policy experiments and welfare measures.} We introduce a permanent carbon price of \$30 per ton of CO$_2$, equal to the social cost of carbon, and follow each market for 30 years from its observed capacities. For each market and policy we simulate 1,000 paths of the NN solution and compare them with the paths without regulation.

Following \citet{fowliereguantryan2016}, we report three welfare measures. Domestic economic surplus, $w_{1t}$, is the sum of consumer surplus, the surplus of domestic firms net of their costs of investment, entry and exit, and government revenue. The second measure, $w_{2t}$, subtracts the damage from domestic emissions, and the third, $w_{3t}$, also subtracts the damage from the emissions of imports. We report the discounted change relative to no regulation,
\begin{equation}\label{eq:cemwelfare}
W_k = \sum_{t=0}^{29} \beta_S^{\,t}\; \E\big[w_{kt} - w_{kt}^0\big], \qquad k = 1, 2, 3,
\end{equation}
where $w_{kt}^0$ is the level without regulation and $\beta_S$ is the social discount factor. As in their accounts, welfare does not count the receipts of a firm that sells capacity.

\begin{table}[!htbp]
\centering
{\footnotesize\setlength{\tabcolsep}{3pt}\renewcommand{\arraystretch}{1.08}
\begin{tabular*}{\textwidth}{@{\extracolsep{\fill}}l*{8}{r}@{}}
\toprule
& \multicolumn{4}{c}{16 markets with $\Nbar \le 5$} & \multicolumn{4}{c}{4 omitted markets, $\Nbar = 6$}\\
\cmidrule(lr){2-5}\cmidrule(l){6-9}
& None & Auction & Output & BTA & None & Auction & Output & BTA\\
\midrule
\multicolumn{9}{@{}l}{\emph{Level without regulation, and change in percent}}\\
Capacity (Mt per year) & 66.9 & $-$63 & $-$22 & $-$53 & 32.3 & $-$66 & $-$21 & $-$53\\
Price (\$ per ton) & 71.4 & 35 & 9 & 40 & 68.4 & 37 & 9 & 40\\
Consumption (Mt per year) & 78.1 & $-$44 & $-$16 & $-$49 & 36.6 & $-$46 & $-$16 & $-$49\\
Imports (Mt per year) & 11.1 & 85 & 22 & $-$9 & 4.3 & 114 & 24 & $-$6\\
Domestic emissions, 30 years (Mt CO$_2$) & 1{,}307 & $-$65 & $-$24 & $-$55 & 625 & $-$67 & $-$23 & $-$55\\
\addlinespace[3pt]
\multicolumn{9}{@{}l}{\emph{Levels}}\\
Firms per market, year 30 & 3.75 & 3.09 & 3.73 & 3.50 & 5.98 & 4.81 & 5.84 & 5.45\\
Import share (\%) & 14 & 47 & 21 & 25 & 12 & 46 & 17 & 21\\
Leakage rate (\%) & & 21 & 15 & $-$3 & & 22 & 14 & $-$2\\
Cost per ton of CO$_2$ avoided (\$) & & 51.9 & 33.8 & 33.3 & & 51.1 & 32.1 & 31.8\\
\bottomrule
\end{tabular*}}
\caption{The industry under a carbon price of \$30 per ton of CO$_2$.}\label{tab:cemoutcomes}

\medskip
\begin{minipage}{0.98\linewidth}
\footnotesize
\textit{Notes:} None: no regulation. Auction: auctioning. Output: output-based updating. Mt: million tons. Means over 30 years and 1,000 simulated paths. The price is weighted across markets by consumption without regulation. Emissions are discounted at $\beta_S$. Leakage rate: rise in the emissions of imports over the cut in domestic emissions. CO$_2$ avoided: cut in domestic emissions minus the rise in the emissions of imports. Its cost is the loss in $W_1$.
\end{minipage}
\end{table}

\paragraph{Changes in equilibrium outcomes.} Table~\ref{tab:cemoutcomes} reports the equilibrium outcomes under the baseline and the three counterfactual policies, separately for the 16 markets included in \citet{fowliereguantryan2016} and the four omitted markets.

Without regulation, the omitted markets are substantially larger and more competitive. Average production capacity per market is almost twice that of the included markets. The average price of cement is \$68.4 per ton, compared with \$71.4 in the included markets. Indeed, the price in the omitted markets is already quite close to the long-run marginal cost of \$66 per ton.

Despite these differences in market structure, the responses to carbon pricing are remarkably similar across the two groups of markets. Under auctioning, production capacity declines by 63\% in the included markets and 66\% in the omitted markets. Cement prices rise by 35\% and 37\%, respectively, while Domestic emissions fall by 65\% and 67\%. One notable difference is the response of imports, which increase by 85\% in the included markets and 114\% in the omitted markets. The similarities are even more pronounced under the other two policies.

Overall, the equilibrium responses to carbon pricing appear remarkably robust to the inclusion of larger and more competitive markets. Whether these similarities also extend to the welfare implications of alternative carbon policies is a question we turn to below.

\paragraph{Welfare implications.}

Table~\ref{tab:cemwelfare} reports the welfare implications of the three carbon policies, separately for the 16 included markets and the four omitted markets. Consistent with \citet{fowliereguantryan2016}, we find that output-based updating delivers the highest welfare, followed by the BTA and auctioning. This ranking holds for both groups of markets and across all three welfare measures.

\begin{table}[!htbp]
\centering
{\footnotesize\setlength{\tabcolsep}{3pt}\renewcommand{\arraystretch}{1.08}
\begin{tabular*}{\textwidth}{@{\extracolsep{\fill}}l*{9}{r}@{}}
\toprule
& \multicolumn{3}{c}{Auctioning} & \multicolumn{3}{c}{Output-based} & \multicolumn{3}{c}{BTA}\\
\cmidrule(lr){2-4}\cmidrule(lr){5-7}\cmidrule(l){8-10}
Markets & 16 & 4 & All & 16 & 4 & All & 16 & 4 & All\\
\midrule
Consumer surplus & $-$27.68 & $-$13.15 & $-$40.83 & $-$8.84 & $-$4.07 & $-$12.91 & $-$30.95 & $-$14.07 & $-$45.02\\
Surplus of domestic firms & $-$20.85 & $-$9.77 & $-$30.62 & $-$7.41 & $-$3.34 & $-$10.75 & $-$17.23 & $-$7.78 & $-$25.01\\
Government revenue & 13.74 & 6.21 & 19.95 & 7.28 & 3.42 & 10.70 & 23.39 & 10.75 & 34.14\\
\addlinespace[2pt]
$W_1$ & $-$34.79 & $-$16.71 & $-$51.50 & $-$8.97 & $-$3.99 & $-$12.97 & $-$24.78 & $-$11.10 & $-$35.88\\
\addlinespace[2pt]
Domestic emissions & 25.47 & 12.55 & 38.02 & 9.32 & 4.32 & 13.63 & 21.62 & 10.28 & 31.90\\
\addlinespace[2pt]
$W_2$ & $-$9.32 & $-$4.16 & $-$13.48 & 0.34 & 0.32 & 0.67 & $-$3.17 & $-$0.82 & $-$3.98\\
\addlinespace[2pt]
Emissions of imports & $-$5.34 & $-$2.74 & $-$8.08 & $-$1.36 & $-$0.58 & $-$1.94 & 0.69 & 0.20 & 0.89\\
\addlinespace[2pt]
$W_3$ & $-$14.66 & $-$6.90 & $-$21.56 & $-$1.01 & $-$0.26 & $-$1.27 & $-$2.47 & $-$0.62 & $-$3.09\\
\midrule
$W_1$, published & $-$33.34 & & & $-$7.72 & & & $-$23.16 & &\\
$W_3$, published & $-$16.51 & & & $-$1.90 & & & $-$4.12 & &\\
\bottomrule
\end{tabular*}}
\caption{Welfare changes at a carbon price of \$30 per ton of CO$_2$, in billions of dollars.}\label{tab:cemwelfare}

\medskip
\begin{minipage}{0.98\linewidth}
\footnotesize
\textit{Notes.} All entries report discounted changes relative to the baseline without regulation over a 30-year horizon, as defined in equation~\eqref{eq:cemwelfare}, in billions of 2000 dollars. The columns labeled ``16'' and ``4'' correspond to the 16 markets included in \citet{fowliereguantryan2016} ($\Nbar\leq5$) and the four omitted markets ($\Nbar=6$), respectively. Changes in emissions are valued at \$30 per ton of CO$_2$, with reductions entering as positive welfare contributions. The last two rows report the published estimates of \citet{fowliereguantryan2016}, taken from their Figure~4 for $W_1$ and Table~F.7 of their online appendix for $W_3$. Differences between our 16-market estimates and the published results reflect differences in grid resolution and numerical implementation, as discussed in Appendix~\ref{app:cemcode}.
\end{minipage}
\end{table}

Including the four omitted markets, however, increases the aggregate cost of carbon pricing. The loss in domestic economic surplus ($W_1$) increases by 48\% under auctioning, 44\% under output-based updating, and 45\% under the BTA, roughly in proportion to the additional production capacity of these markets. Across all 20 markets, these losses amount to \$51.5~billion, \$13.0~billion, and \$35.9~billion.

Interestingly, a different picture emerges once we account for the environmental benefits of carbon pricing. Including the four omitted markets increases the welfare loss in $W_3$ by 47\% under auctioning, but by only 26\% under output-based updating and 25\% under the BTA. As Table~\ref{tab:cemoutcomes} shows, under the latter two policies, the average cost of abatement is approximately \$33--34 per ton of CO$_2$ in the included markets and \$32 in the omitted markets. Given a social cost of carbon of \$30 per ton, this modest difference translates into lower net welfare loss per ton of CO$_2$ avoided in the omitted markets.

Two features of the omitted markets may help explain these differences. First, these markets are more competitive, potentially mitigating the adverse interaction between carbon pricing and preexisting market power. Second, all four omitted markets face import competition, allowing the BTA to mitigate emissions leakage and the transfer of surplus to foreign suppliers. In contrast, six of the original 16 markets have no imports, making the BTA equivalent to auctioning in these markets.

\section{Conclusion}

For more than three decades, the framework of \citet{ericsonpakes1995} has provided a natural starting point for studying the evolution of market structure in concentrated industries. The computational burden of this framework, however, has also shaped the types of economic environments and policy questions that researchers were able to study. In this paper, we show that recent advances in deep learning can substantially relax these computational constraints while retaining the familiar framework of Markov perfect equilibrium.

Our ability to approximate full-information equilibria in large industries provides a useful benchmark for the development of more parsimonious models of firm behavior. For example, how large does an industry have to be before the strategic interactions among individual firms become economically negligible? Our numerical experiments suggest that the answer may depend as much on the distribution of firm capabilities as on the number of firms.

We see particular promise in applications of our method at the intersection of industrial organization and international trade. In many industries of considerable policy interest, a relatively small number of firms account for a substantial share of world production. Yet, these firms operate across countries with very different economic and policy environments. An equally important consideration is that many of these industries are closely connected through input-output relationships. Even when each industry consists of only a handful of firms, jointly modeling the evolution of market structure across several interrelated industries can quickly become computationally prohibitive. Our method opens up the possibility of studying dynamic oligopoly across multiple industries.

Finally, the computational cost of solving dynamic games has traditionally limited researchers to evaluating a relatively small number of policy counterfactuals. The design of optimal policies poses a considerably more demanding computational problem, particularly when governments take into account the policy responses of their trading partners. We hope that the methods developed in this paper will facilitate a broader quantitative analysis of these questions.

\singlespacing

\bibliographystyle{ecta}
\bibliography{references}

\newpage
\onehalfspacing
\appendix

\counterwithin{figure}{section}\counterwithin{table}{section}
\section*{Appendix}

\section{Neural Networks as Function Approximators}\label{app:nn}\label{app:implnn}
In this appendix, we explain how to use neural networks (NNs) to parameterize high-dimensional value and policy functions.

NNs are a class of function approximators. An NN approximates an unknown function $f(z)$ of $d$-dimensional inputs $z = (z_1, \dots, z_d)$ by a function $\hat f(z; \nnp)$ with unknown parameters $\nnp$. An important feature of this class is that $\hat f$ is a composition of many simple functions. In computer science, each of these functions is referred to as a \emph{layer}.

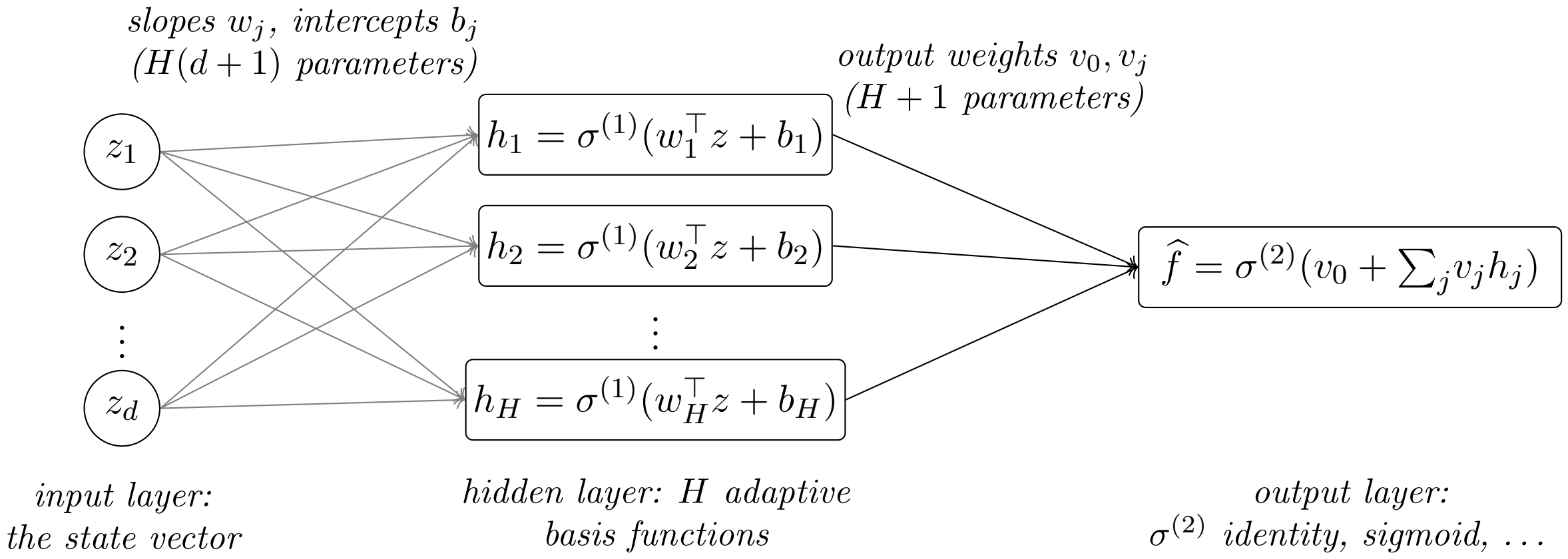
\begin{figure}[!ht]
\centering
\begin{tikzpicture}[x=1cm,y=0.85cm,
  every node/.style={font=\small},
  neuron/.style={circle,draw,minimum size=7.5mm,inner sep=0pt},
  unit/.style={rectangle,rounded corners=2pt,draw,minimum width=3.4cm,minimum height=8mm,inner sep=2pt},
  lay/.style={font=\linespread{1}\footnotesize\itshape,align=center}]
\node[neuron] (x1) at (0,3.1)  {$z_{1}$};
\node[neuron] (x2) at (0,1.9)  {$z_{2}$};
\node         (xv) at (0,1.0)  {$\vdots$};
\node[neuron] (xd) at (0,0.1)  {$z_{d}$};
\node[unit] (h1) at (5.3,3.3)  {$h_{1}=\sigma^{(1)}(w_{1}^{\top}z+b_{1})$};
\node[unit] (h2) at (5.3,2.0)  {$h_{2}=\sigma^{(1)}(w_{2}^{\top}z+b_{2})$};
\node       (hv) at (5.3,1.1)  {$\vdots$};
\node[unit] (hJ) at (5.3,0.2)  {$h_{H}=\sigma^{(1)}(w_{H}^{\top}z+b_{H})$};
\node[unit,minimum width=4.2cm] (out) at (12.2,1.75) {$\widehat{f}=\sigma^{(2)}(v_{0}+{\textstyle \sum_{j}}v_{j}h_{j})$};
\foreach \i in {x1,x2,xd}{\foreach \j in {h1,h2,hJ}{\draw[->,gray] (\i.east) -- (\j.west);}}
\foreach \j in {h1,h2,hJ}{\draw[->] (\j.east) -- (out.west);}
\node[lay] at (1.8,4.35) {slopes $w_{j}$, intercepts $b_{j}$\\ ($H(d+1)$ parameters)};
\node[lay] at (8.65,3.95)  {output weights $v_{0},v_{j}$\\ ($H+1$ parameters)};
\node[lay] at (0,-1.15)   {input layer:\\ the state vector};
\node[lay] at (5.3,-1.15) {hidden layer: $H$ adaptive\\ basis functions};
\node[lay] at (12.2,-1.15) {output layer:\\ $\sigma^{(2)}$ identity, sigmoid, \dots};
\end{tikzpicture}
\caption{NN with one hidden layer.}\label{fig:nn1}
\end{figure}

To fix ideas, we first present an NN with one hidden layer (Figure~\ref{fig:nn1}). It is a composition of two functions, the hidden layer and the output layer:
\begin{equation*}
h_j = \underbrace{\sigma^{(1)}\big(w_j^{\top} z + b_j\big)}_{\text{hidden layer}}, \quad j = 1, \dots, H, \qquad\quad \hat f(z; \nnp) = \underbrace{\sigma^{(2)}\Big(v_0 + \sum_{j = 1}^{H} v_j h_j\Big)}_{\text{output layer}}.
\end{equation*}
The hidden layer maps the inputs $z$ into $H$ basis functions $h_j$, and the output layer maps a weighted sum of these basis functions into $\hat f$. The parameters $\nnp$ are the slopes $w_j$, the intercepts $b_j$, as well as $v_0$ and $v_j$. The nonlinear \emph{activation functions} $\sigma^{(1)}$ and $\sigma^{(2)}$ are given without unknown parameters, for example $\max\{0, u\}$, $\exp(u)$, or $\tanh(u)$.

A \emph{deep} NN has several hidden layers (Figure~\ref{fig:nnP}). The output of each layer is the input of the next one. Starting from the input layer $h^{(0)} = z$, layer $p$ function is
\begin{equation}\label{eq:nnlayers}
h^{(p)} = \sigma^{(p)}\big(A^{(p)} h^{(p - 1)} + b^{(p)}\big), \qquad p = 1, \dots, P,
\end{equation}
where $\sigma^{(p)}$ is an element-wise nonlinear activation function. The output of the last layer gives $\hat f(z; \nnp) = h^{(P)}$. The parameters $\nnp$ now include all the matrices $A^{(p)}$ and vectors $b^{(p)}$.

\begin{figure}[!ht]
\centering
\begin{tikzpicture}[x=1cm,y=0.85cm,
  every node/.style={font=\small},
  neuron/.style={circle,draw,minimum size=7.5mm,inner sep=0pt},
  lay/.style={font=\linespread{1}\footnotesize\itshape,align=center}]
\node[neuron] (x1) at (0,2.9)  {$z_{1}$};
\node[neuron] (x2) at (0,1.7)  {$z_{2}$};
\node         (xv) at (0,0.8)  {$\vdots$};
\node[neuron] (xd) at (0,-0.1) {$z_{d}$};
\node[neuron] (a1) at (3.0,3.3)  {};
\node[neuron] (a2) at (3.0,2.2)  {};
\node         (av) at (3.0,1.4)  {$\vdots$};
\node[neuron] (a3) at (3.0,0.55) {};
\node[neuron] (a4) at (3.0,-0.55){};
\node (m1) at (5.9,3.3)  {$\cdots$};
\node (m2) at (5.9,2.2)  {$\cdots$};
\node (mv) at (5.9,1.4)  {$\vdots$};
\node (m3) at (5.9,0.55) {$\cdots$};
\node (m4) at (5.9,-0.55){$\cdots$};
\node[neuron] (b1) at (8.8,3.3)  {};
\node[neuron] (b2) at (8.8,2.2)  {};
\node         (bv) at (8.8,1.4)  {$\vdots$};
\node[neuron] (b3) at (8.8,0.55) {};
\node[neuron] (b4) at (8.8,-0.55){};
\node[neuron,minimum size=9mm] (out) at (12.4,1.4) {$\widehat{f}$};
\foreach \i in {x1,x2,xd}{\foreach \j in {a1,a2,a3,a4}{\draw[->,gray] (\i) -- (\j);}}
\foreach \i in {a1,a2,a3,a4}{\foreach \j in {m1,m2,m3,m4}{\draw[gray!60] (\i) -- (\j);}}
\foreach \i in {m1,m2,m3,m4}{\foreach \j in {b1,b2,b3,b4}{\draw[->,gray!60] (\i) -- (\j);}}
\foreach \j in {b1,b2,b3,b4}{\draw[->] (\j) -- (out);}
\node[lay] at (0,-1.7)    {input layer\\ $h^{(0)}=z$};
\node[lay] at (3.0,-1.7)  {hidden\\ layer 1};
\node[lay] at (5.9,-1.7)  {hidden layers\\ $2,\dots,P-2$};
\node[lay] at (8.8,-1.7)  {hidden\\ layer $P-1$};
\node[lay] at (12.4,-1.7) {output layer $P$\\ $\widehat{f}=\sigma^{(P)}(A^{(P)}h^{(P-1)}+b^{(P)})$};
\end{tikzpicture}
\caption{NN with hidden layers $1,\dots,P-1$ and output layer $P$.}\label{fig:nnP}
\end{figure}

\paragraph{Value and policy functions.} The conventional method stores values and policies in a table with one entry for each state. When we parameterize these functions by NNs, the parameters $\nnp$ replace the entries of the table as the unknowns. In the quality ladder model, two NNs approximate $W(0 \mid \omega, s)$ and $\Delta W(\omega, s)$ in equation~\eqref{eq:Wnn}. Their inputs are the firm's own quality level and the number of rivals at each quality level, so that the number of inputs does not depend on the number of firms. We don't need to use NN to parameterize policy functions separately, as in \cite{pakesmcguire1994} investment, exit, and entry all follow closed-form solutions given $\What^0$ and $\Delta\What$ (Section~\ref{sec:nn}). In the carbon pricing application, we parameterize both value and policy functions with NNs. The architecture of the NNs and the numerical implementation of the training algorithm are documented in our tutorial code \url{https://yangycpku.github.io/DeepIO/}.

\section{Appendix to the Empirical Application on Carbon Pricing}\label{app:cement}

\subsection{Model Details}\label{app:cemmodel}

\paragraph{Cournot equilibrium.} Domestic firms face the residual demand $Q(p) = D(p) - I(p)$, with $I(p - \tau e_I)$ in place of $I(p)$ under the BTA. Let $\tau_i$ denote firm $i$'s carbon cost per ton of output, net of the permits that this ton earns. It equals $\tau (e_i - b)$ under output-based updating and $\tau e_i$ under the other two policies. An interior output satisfies the first-order condition
\begin{equation}\label{eq:cemfoc}
p + \frac{q_i}{Q'(p)} = \mathit{mc} + \tau_i + \frac{2\kappa}{\omega_i}\, \max\Big\{\frac{q_i}{\omega_i} - \bar u,\ 0\Big\}.
\end{equation}
Given the price, this condition determines the output of each firm, which we restrict to $[0, \omega_i]$. The equilibrium price equates the sum of these outputs with $Q(p)$.

In the long run, producing one more ton per year also requires one more ton of capacity, which costs $(1/\beta - 1)\,c = \$18.99$ per year. Together with $\mathit{mc} = \$46.99$, this gives the long-run marginal cost of \$66 in Section~\ref{sec:cemwelfare}.

\paragraph{Investment, exit, and entry.} Because the private shocks are normally distributed, the expectations in equation~\eqref{eq:cementbellman} have closed forms. Let $\mu$ and $\sigma$ with the corresponding subscript denote the mean and the standard deviation of a shock, let $F$ and $f$ denote the standard normal distribution and density functions, and define $h(y) = yF(y) + f(y)$. A firm that adjusts its capacity changes it by at least 20 thousand tons, as in the authors' replication package. Within this restriction and the capacity bounds, $x_i$ maximizes $\beta W(\omega_i + x \mid \cdot) - c\,x$. The gain from this adjustment before the fixed cost is $\Delta_i = \beta W(\omega_i + x_i \mid \cdot) - c\,x_i - \beta W(\omega_i \mid \cdot)$. A continuing firm adjusts its capacity if $\Delta_i$ exceeds $\gamma_i$, which has probability $P^a_i$. The value of staying, before $\gamma_i$ is drawn, is $U_i$. The firm exits if $\phi_i$ exceeds $U_i$, which has probability $P^x_i$. These objects and the value of the firm are
\begin{equation}\label{eq:cemchoice}
\begin{aligned}
P^a_i &= F\Big(\frac{\Delta_i - \mu_\gamma}{\sigma_\gamma}\Big), &\qquad U_i &= \beta W(\omega_i \mid \cdot) + \sigma_\gamma\, h\Big(\frac{\Delta_i - \mu_\gamma}{\sigma_\gamma}\Big),\\
P^x_i &= F\Big(\frac{\mu_\phi - U_i}{\sigma_\phi}\Big), & V(\omega_i, e_i, s_{-i}) &= \pi(\omega_i, e_i, s_{-i}) + U_i + \sigma_\phi\, h\Big(\frac{\mu_\phi - U_i}{\sigma_\phi}\Big).
\end{aligned}
\end{equation}
A potential entrant enters with probability $P^e_i = F\big((V^e(s_{-i}) - \mu_\gamma - \mu_e)/(\sigma_\gamma^2 + \sigma_e^2)^{1/2}\big)$, where $V^e$ is the value of entry in equation~\eqref{eq:cemententry}, and $\mu_e$ and $\sigma_e$ refer to the entry cost $\phi^e_i$.

At the end of the year, an incumbent rival has left, has kept its capacity, or has moved to its target capacity, and a vacant slot either remains vacant or receives an entrant. The continuation value $W$ is therefore a sum over at most $3^{\Nbar - 1}$ joint outcomes of the rivals, whose probabilities follow from $P^a_j$, $P^x_j$, and $P^e_j$ at each rival's own state.

\paragraph{Scrap value.} In \citet{fowliereguantryan2016}, an exiting firm receives its profit for the year and its scrap value $\phi_i$, but no payment for its installed capacity. Their estimation, in contrast, credits the sale of this capacity at $c$ per ton. We follow the equations and make no such payment. The solver in their replication code makes none either. If exiting firms also sold their capacity, the ranking of the three policies by $W_1$ would not change, while the advantage of output-based updating over the BTA in $W_3$ would narrow from \$1.8~billion to \$0.4~billion in the 20 markets.

\subsection{Welfare Measures}\label{app:cemaccounts}

In each year, the first welfare measure in equation~\eqref{eq:cemwelfare} is
\begin{equation*}
w_{1t} = \underbrace{\frac{p\, D(p)}{\eta - 1}}_{\text{consumer surplus}} + \underbrace{\sum_i \Big[\pi_i + \chi_i \phi_i - a_i \big(\gamma_i + c \max\{x_i, 0\}\big) - \lambda_i \phi^e_i\Big]}_{\text{surplus of domestic firms}} + \underbrace{\tau \sum_i (e_i q_i - A_i) + \tau\, e_I I}_{\text{government revenue}},
\end{equation*}
where $\chi_i = 1$ if firm $i$ exits, $\lambda_i = 1$ if it enters, and $a_i = 1$ if it enters or adjusts its capacity. Otherwise, these indicators are zero. The last term, the revenue from the charge on imports $I$, applies only under the BTA. The other two measures subtract the damage from emissions,
\begin{equation*}
w_{2t} = w_{1t} - 30 \sum_i e_i q_i, \qquad w_{3t} = w_{2t} - 30\, e_I I,
\end{equation*}
where \$30 is the social cost of carbon, which also applies without regulation. We do not count the profits of foreign suppliers.

\subsection{Comparison with \texorpdfstring{\citet{fowliereguantryan2016}}{Fowlie et al. (2016)}'s Replication Code}\label{app:cemcode}
For the three alternative policies, our rerun of \citet{fowliereguantryan2016}'s code reproduces the prices and welfare changes in Table~F.7 of their online appendix up to \$1~million. However, their code departs from the model in their paper in a few places, and our solutions follow the model.

The main difference concerns the first-order condition for output. The cost function $C(q; \omega)$ in their paper (and in our code) implies the FOC equation~\eqref{eq:cemfoc}, whereas their code solves a different FOC:
\begin{align*}
\text{Model in Paper:}\quad & p + \frac{q_i}{Q'(p)} = \mathit{mc} + \tau_i + \frac{2\kappa}{\omega_i}\, \max\Big\{\frac{q_i}{\omega_i} - \bar u,\ 0\Big\},\\[4pt]
\text{Code:}\quad & p + \frac{q_i}{Q'(p)} = \mathit{mc} + \tau_i + 2\kappa\, \max\Big\{\frac{q_i}{\omega_i} - \bar u,\ 0\Big\}.
\end{align*}
The code omits the division of the utilization penalty by capacity $\omega_i$, which is measured in thousand tons. For a firm with a capacity of one million tons, the penalty at full capacity then raises marginal cost by about \$211 per ton, compared with \$0.21 under the cost function in their paper. As a result, firms in the code use only 88\% of their capacity in the absence of regulation, whereas firms in our solutions use virtually all of it.

\begin{table}[!ht]
\centering
{\footnotesize\setlength{\tabcolsep}{6pt}\renewcommand{\arraystretch}{1.05}
\begin{tabular}{@{}l*{6}{r}@{}}
\toprule
& \multicolumn{3}{c}{$W_1$} & \multicolumn{3}{c}{$W_3$}\\
\cmidrule(lr){2-4}\cmidrule(l){5-7}
& Auction & Output & BTA & Auction & Output & BTA\\
\midrule
Published results & $-$33.34 & $-$7.72 & $-$23.16 & $-$16.51 & $-$1.90 & $-$4.12\\
\quad + Model in their paper instead of the code & $-$2.22 & $-$1.28 & $-$2.06 & + 1.03 & + 0.72 & + 1.12\\
\quad + NNs instead of the five-point grid & + 0.78 & + 0.03 & + 0.43 & + 0.82 & + 0.17 & + 0.52\\
= Our solutions & $-$34.79 & $-$8.97 & $-$24.78 & $-$14.66 & $-$1.01 & $-$2.47\\
\bottomrule
\end{tabular}}
\caption{From the published welfare to ours, 16 markets with $\Nbar \le 5$ (\$ billion).}\label{tab:cemdecomp}

\medskip
\begin{minipage}{0.92\linewidth}
\footnotesize
\textit{Notes.} Carbon price of \$30 per ton of CO$_2$. Auction: auctioning. Output: output-based updating. Entries may not add up exactly because of rounding.
\end{minipage}
\end{table}

Table~\ref{tab:cemdecomp} decomposes the difference between the published welfare changes and ours into two steps. The first step solves the model in their paper instead of the one in the code. It accounts for more than half of the difference in $W_3$. Since firms now operate at full capacity in the absence of regulation, a carbon price avoids more emissions than in the code, and $W_3$ rises by \$0.7 to \$1.1~billion. The second step replaces the five-point grid by the NNs and raises $W_3$ by a further \$0.2 to \$0.8~billion. In $W_1$, the two steps have opposite signs. Neither step changes the ranking of the policies.

\end{document}